\documentclass[twocolumn]{aastex701}

\begin{document}

\title{Bar properties as a function of galaxy mass, gas content and environments}

\shorttitle{Bar properties}
\shortauthors{Kim et al.}

\author[0000-0002-5857-5136]{Taehyun Kim}
\affiliation{Department of Astronomy, Yonsei University, 50 Yonsei-ro, Seodaemun-gu, Seoul 03722, Republic of Korea}
\affiliation{Department of Astronomy and Atmospheric Sciences, Kyungpook National University, Daegu 41566, Republic of Korea}
\email[show]{tkim.astro@gmail.com}

\author[0000-0003-1775-2367]{Dimitri A. Gadotti}
\affiliation{Centre for Extragalactic Astronomy, Department of Physics, Durham University, South Road, Durham DH1 3LE, UK}
\email{dimitri.a.gadotti@durham.ac.uk}

\author[(0000-0002-0897-3013]{Francesca Fragkoudi}
\affiliation{Institute for Computational Cosmology, Department of Physics, Durham University, South Road, Durham DH1 3LE, UK}
\email{francesca.fragkoudi@durham.ac.uk}

\author[0000-0003-2779-6793]{Yun Hee Lee}
\affiliation{Department of Physics \& Astronomy, Seoul National University, Seoul 08826, Republic of Korea}
\affiliation{Department of Astronomy and Atmospheric Sciences, Kyungpook National University, Daegu 41566, Republic of Korea}
\email{yhinjesus@gmail.com}

\author[0000-0003-4625-229X]{Woong-Tae Kim}
\affiliation{Department of Physics \& Astronomy, Seoul National University, Seoul 08826, Republic of Korea}
\affiliation{SNU Astronomy Research Center, Seoul National University, Seoul 08826, Republic of Korea}
\email{wkim@astro.snu.ac.kr}

\author[0000-0003-1544-8556]{Myeong-gu Park}
\affiliation{Department of Astronomy and Atmospheric Sciences, Kyungpook National University, Daegu 41566, Republic of Korea}
\email{mgp@knu.ac.kr}

\author[0000-0002-3560-0781]{Minjin Kim}
\affiliation{Department of Astronomy, Yonsei University, 50 Yonsei-ro, Seodaemun-gu, Seoul 03722, Republic of Korea}
\email{mkim.astro@yonsei.ac.kr}

\author[0009-0002-0251-9570]{Seungwon Baek}
\affiliation{Department of Physics \& Astronomy, Seoul National University, Seoul 08826, Republic of Korea}
\email{bsw1027@snu.ac.kr}

\author[0000-0003-3153-5123]{Kar\'{i}n Men\'{e}ndez-Delmestre}
\affiliation{Universidade Federal do Rio de Janeiro, Observat\'orio do Valongo, Ladeira Pedro Ant\^onio, 43, Sa\'ude CEP 20080-090 Rio de Janeiro, RJ, Brazil}
\email{kmd@astro.ufrj.br}

\author[0000-0002-7202-4373]{Dajeong Jang}
\affiliation{Korea Astronomy and Space Science Institute (KASI), 776 Daedeokdae-ro, Yuseong-gu, Daejeon 34055, Republic of Korea}
\email{d.djeong.jang@gmail.com}

\author[0009-0007-3523-5140]{Yasmin Cavalcante-Coelho}
\affiliation{Universidade Federal do Rio de Janeiro, Observat\'orio do Valongo, Ladeira Pedro Ant\^onio, 43, Sa\'ude CEP 20080-090 Rio de Janeiro, RJ, Brazil}
\email{ycoelho@ov.ufrj.br}

\begin{abstract}
\added{Numerical simulations predict that bars become longer, stronger, and more slowly rotating over time, but the strong dependence of bar properties on stellar mass complicates direct observational tests.} Using 170 nearby barred galaxies from MaNGA and DESI, we examine how bar length, strength, and pattern speed depend on stellar mass, gas content, and environment. We find that $\sim$25\% of visually identified barred galaxies have $A_{2} < 0.2$, implying that bar fractions based solely on $A_{2} \geq 0.2$ may be considerably underestimated. At fixed stellar mass, longer bars are systematically stronger and rotate more slowly (lower $\Omega_{\rm bar}$ and $\Omega_{\rm bar}/\Omega_{\rm disk}$). In contrast, $\mathcal{R}$ ($\equiv R_{\rm CR}/R_{\rm bar}$) yields the opposite trend, suggesting that conclusions about bar rotation depend on the adopted diagnostic.
Gas-rich galaxies tend to host shorter, weaker bars, broadly consistent with simulations, although elevated pattern speeds are found mainly in high-mass systems. Rapidly rotating bars (high $\Omega_{\rm bar}$ and $\Omega_{\rm bar}/\Omega_{\rm disk}$) tend to reside in low-density environments, while slowly rotating bars are found across all environments. Bars in clusters are comparable to or slightly longer than those in filaments at fixed stellar mass. Multivariate analysis shows that bar length correlates most strongly with bar strength, followed by SFR, while environment has only a weak indirect effect, likely via gas content. 
\added{Overall, our results support an evolutionary picture in which bars become longer, stronger, and more slowly rotating over time. However, some bars in low-mass galaxies may be born slow rather than slowing gradually, while others remain fast in gas-rich galaxies or low-density environments.}
\end{abstract}




\section{Introduction}
\label{sec:introduction}


Galactic bars are prevalent structures, found in roughly two-thirds of nearby disk galaxies, and have been observed up to $z\sim4$, though with a much lower bar fraction (e.g., \citealt{devaucouleurs_91, eskridge_00, menendez_delmestre_07, masters_11, buta_15, lee_19, wang_25} for nearby galaxies; \citealt{abraham_99, jogee_04, sheth_08, simmons_14, costantin_23, guo_23, leconte_24, leconte_26, geron_25} for galaxies with $z>0.1$).


Bars are highly efficient at redistributing angular momentum within their host galaxies. Theoretical and numerical studies have shown that, as non-axisymmetric structures, bars can funnel gas toward the central regions (e.g., \citealt{athanassoula_92a, kim_w_12a, kim_w_12b, sormani_18a}).
Observational studies provide supporting evidence for some of these processes \added{for nearby galaxies}, showing that barred galaxies tend to exhibit enhanced central star formation (\citealt{ho_97, ellison_11, sanchez_blazquez_11, lin_17}) while also regulating star formation outside the central region (\citealt{sheth_00, spinoso_17, Khoperskov_18, james_18, fraser-mckelvie_20a, george_20, kim_24a, zee_25}). Central star formation can give rise to nuclear structures such as nuclear disks, rings, spirals, and secondary bars (\citealt{vandeven_10, erwin_04, erwin_24, delorenzo-caceres_19b, Gadotti_20, desafreitas_23a, gadotti_25}). The impact of bars is not only limited to the central region. Observations have also revealed morphological features such as inner and outer rings, spiral arms, and dark gaps (\citealt{buta_09a, salo_10, buta_17b, james_18, aguerri_23b, kim_25b}), indicating that bars can significantly reshape the mass distribution of galaxies. Collectively, these effects make bars one of the main drivers of secular evolution in disk galaxies (e.g., \citealt{kormendy_04, gadotti_11}).

Numerical simulations show that as barred galaxies evolve, bars lose angular momentum to the dark matter halo, outer disk, or bulge \citep{debattista_00, athanassoula_03, saha_12, jang_23, jang_24, baek_25}. As a result, bars become longer, stronger, and rotate more slowly (\citealt{tremaine_84a, debattista_00, athanassoula_03, martinez-valpuesta_06, seo_19, ghosh_24a, habibi_24}). Indeed, observational studies \added{on nearby galaxies support} that longer bars are generally stronger (\citealt{elmegreen_07, guo_19, cuomo_20}) and have lower pattern speeds (\citealt{jfont_17, cuomo_20, garma-oehmichen_20, Lee_22, geron_23}). \added{Using Galaxy Zoo classifications to separate weak and strong bars}, \citet{geron_23} find that strong bars tend to have lower $\Omega_{\rm bar}$, though weak and strong bars still significantly overlap.

Gas content is also a key regulator of bar formation and subsequent evolution. Simulations indicate that high gas fractions delay bar formation and suppress bar growth (e.g., \citealt{bournaud_05b, berentzen_07, romano-diaz_08b, villa_vargas_10, athanassoula_13, algorry_17, seo_19, beane_23, kwak_26a}). Observational evidence similarly suggests that abundant gas can inhibit bar formation \citep{masters_12}. Consequently, simulations have shown that gas-rich galaxies tend to host bars that remain relatively weaker, shorter, and characterized by higher pattern speeds, highlighting the moderating effect of gas on the bar properties (e.g., \citealt{athanassoula_13, seo_19, baek_26xx}).

\added{Furthermore, the formation and evolution of bars are influenced by the environment of their host galaxies. The environmental dependence of the bar fraction has been one of the most extensively studied aspects of barred galaxies. 
Previous observational studies, however, have reported conflicting results. Some find an enhanced bar fraction in high-density environments \citep{barway_11, skibba_12, lin_14}, whereas others report little or no significant correlation \citep{aguerri_09, li_09, cameron_10, mendez-abreu_10, marinova_12}.}
\added{Tidal interactions add further complexity. Observationally, close galaxy pairs have been reported to show a reduced bar fraction \citep{li_26}.}  Numerical simulations have also explored how galaxy interactions affect bar length and strength.
Mild encounters, such as fly-bys, generally do not significantly modify bar properties \citep{martinez-valpuesta_17, lokas_21a, zheng_25a, zheng_25b, merrow_26}, whereas stronger interactions can produce bars that are longer, stronger, and more slowly rotating than those formed in isolation \citep{lokas_16, peschken_19, kodama_26xx}.
Beyond tidal interactions, \added{the dark matter potential of the host halo can also influence bar evolution, with simulations indicating that cluster environments promote bar formation and growth} \citep{lokas_16, kwak_19}.

Observations indicate that bars in high-density environments rotate more slowly than those in low-density environments \citep{puczek_26}. However, observational constraints on bar length are not fully consistent. Bars in clusters are on average found to be longer than those in the field (\citealt{barazza_09}). In contrast, bars in the Virgo cluster are found to be considerably shorter than those in filaments and the field \citep{aguerri_23b, cuomo_26}.
These contrasting results highlight the need for a larger and more diverse sample across environments to fully understand how the environment shapes the bar properties.

A critical complication in studies of the bar properties is their strong dependence on host galaxy mass. Observationally, more massive galaxies tend to host longer and stronger bars \citep{diaz-garcia_16a, jfont_17, erwin_18, kim_21, aguerri_23b}.
\citet{Semczuk_24} trace the evolution of bar pattern speeds in the TNG50-1 cosmological simulations \added{for a sample of 62 barred galaxies spanning stellar masses of $10^{10}$--$10^{11.2}\,M_\odot$}, and find a clear mass dependence in bar slowdown. Bars that start with high pattern speeds and undergo rapid deceleration are preferentially found in more massive galaxies, whereas lower-mass galaxies tend to host bars with lower initial $\Omega_{\rm bar}$ that remain nearly constant throughout the simulation \added{\citep{Semczuk_24}}. This mass dependence is further supported by N-body simulations of isolated galaxies, in which bars in low-mass systems are found to be shorter and weaker and to experience less deceleration than their high-mass counterparts \citep{jang_25}.
Furthermore, other galaxy properties, including gas fraction, morphology, and environment, are intrinsically coupled with the host galaxy mass, implying that their correlations with bar properties may partly or entirely reflect an underlying mass dependence rather than a direct physical connection. Consequently, some of the conflicting results in the literature may arise from insufficient control of this mass dependence, making it essential to account for host galaxy mass when interpreting bar properties.

In this work, we aim to provide a comprehensive observational characterization of the main bar properties — bar length, strength, and pattern speed measured in a homogeneous and consistent manner.
\added{To this end, we divide our sample into several mass bins to control for the dominant mass dependence, and examine how bar properties additionally depend on gas content and environment within each bin.}
This approach provides robust observational constraints that can be directly compared with theoretical predictions from numerical simulations.

This paper is organized as follows. In Section 2, we describe the observational data, sample selection, and methodology to measure bar properties. Section 3 presents the relationships among bar length, strength, and pattern speed. Section 4 examines how bar properties vary as a function of gas fraction. In Section 5, we investigate the influence of the environment on bar properties. In Section 6, we analyze which factors most strongly determine bar length. Finally, we summarize our conclusions in Section 7.




\section{Sample and Data Analysis} \label{sec:data}
\subsection{Sample Selection}

We construct our sample of barred galaxies from the catalog of \citet{geron_23}. The barred galaxy sample was initially identified from the Galaxy Zoo DESI catalog \citep{walmsley_23}, \added{based on imaging from the Dark Energy Spectroscopic Instrument (DESI) Legacy Imaging Surveys Data Release 10 \citep{dey_19}.}
Morphological classifications were obtained using deep-learning models trained on volunteer classifications from the Galaxy Zoo DECaLS project \citep{walmsley_22}, with a training set comprising approximately 401,000 galaxies and $\sim$10 million classifications.

From this parent sample, \citet{geron_23} measured bar pattern speeds, $\Omega_{\rm bar}$, using integral field spectroscopy from the Mapping Nearby Galaxies at APO (MaNGA) survey \citep{bundy_15}, applying the Tremaine–Weinberg (TW) method \citep{tremaine_84a}, which has been shown to reliably measure bar pattern speeds even at high redshifts \citep{roshan_25}. \added{The TW method requires galaxies with regular stellar kinematics, inclinations in the range $20^\circ < i < 70^\circ$, and bars offset by at least $10^\circ$ from the disk major or minor axis. Galaxies not satisfying these requirements were excluded. \citet{geron_23} further constructed a volume-limited sample by imposing a redshift cut of $0.01 < z < 0.05$ and an absolute $r$-band magnitude cut of $M_r < -18.96$, in order to avoid selection effects. These criteria, together with additional quality cuts on the TW fits (see \citealt{geron_23} for details), yielded a final sample of 225 barred galaxies with reliably measured bar pattern speeds.}
\added{This represents a substantial increase over previous TW-based samples derived from integral-field spectroscopy, such as \citet{aguerri_15} (15 galaxies, CALIFA), \citet{guo_19} (53 galaxies, MaNGA), and \citet{garma-oehmichen_22} (97 galaxies, MaNGA). To our knowledge, \citet{geron_23} provide the largest sample to date of barred galaxies with homogeneously measured $\Omega_{\rm bar}$ and corotation radii ($R_{\rm CR}$). The galaxies span a stellar mass range of $9.9 \lesssim \log(M_\ast/M_\odot) \lesssim 11.5$, covering a variety of morphological types and bar strengths, including both weak and strong bars.}

In this study, we estimate bar strength, which requires deprojected galaxy images. We therefore apply additional selection criteria to the initial sample of 225 barred galaxies from \citet{geron_23} to ensure reliable image deprojection while preserving the accuracy of $\Omega_{\rm bar}$. We visually inspect the galaxy images and retain systems with clearly identifiable bars. Using the inclination and position angles (PA) of the galaxy and bar provided in the catalog, we deproject each galaxy image. The resulting images are then examined to confirm that the outer isophotes appear approximately circular. We further select galaxies for which the bar PA is consistent with our visual assessment (see details in \citealt{kim_25b}), leaving 179 galaxies. 

In addition, we include only galaxies with reliable estimates of the corotation radius, $R_{\rm CR}$, satisfying $\Delta \Omega_{\rm bar}/\Omega_{\rm bar} < 1$, where $\Delta \Omega_{\rm bar}$ denotes the uncertainty range of $\Omega_{\rm bar}$. 
We adopt $R_{\rm 25}$, the radius at the $B$-band surface brightness of 25~mag~arcsec$^{-2}$, which serves as a measure of the galaxy size, from HyperLEDA \citep{paturel_03, makarov_14}. We select only galaxies with valid measurements for all relevant parameters, resulting in a final sample of 170 barred galaxies.

\subsection{Data Analysis}
We adopt the measurements of the bar pattern speed ($\Omega_{\rm bar}$), bar length ($R_{\rm bar}$), and asymptotic velocity ($V_{\rm asym}$) from \citet{geron_23}, where these quantities were derived using a consistent methodology applied uniformly across the sample.
To characterize the rotation curves of the galaxies, \citet{geron_23} model the observed velocities using a two-parameter arctan function following \citet{courteau_97}. The rotation curve is described as

\begin{equation}
    V_{\rm rot} = \frac{2}{\pi} V_{\rm asym} \arctan \left( \frac{r}{r_{\rm tran}} \right),
\end{equation}
where, $V_{\rm asym}$ is the asymptotic velocity, and $r_{\rm tran}$ is the transition radius at which the rotation curve begins to flatten. Using $V_{\rm asym}$ and $R_{\rm 25}$, we estimate the rotation speed of the disk at $r = R_{\rm 25}$, which is used to normalize the bar pattern speed. We then compute the angular speed of the disk, $\Omega_{\rm disk} = V_{\rm rot}/R_{\rm 25}$, following \citet{jfont_17}.
\added{Stellar mass and star formation rate (SFR) are taken from the Pipe3D value-added catalog \citep{sanchez_16a, sanchez_16b}, which are derived from spectral fitting of the MaNGA integral-field spectroscopy. Stellar masses are obtained from stellar population synthesis fitting, while SFRs are estimated from the dust- and aperture-corrected H$\alpha$ flux. For our sample, the typical uncertainties are $\sim$0.07 dex for both $\log(M_\ast/M_\odot)$ and $\log({\rm SFR})$.}

We estimate the bar strength using $r$-band images from the DESI Legacy Imaging Surveys Data Release 10 (DR10; \citealt{dey_19}). The DESI Legacy Surveys combine optical imaging from three wide-area surveys: the Dark Energy Camera Legacy Survey (DECaLS; \citealt{flaugher_15}), the Beijing–Arizona Sky Survey (BASS; \citealt{zou_17_bass}), and the Mayall $z$-band Legacy Survey (MzLS; \citealt{dey_16, dey_19}).
The images have a pixel scale of $0.262''$ pixel$^{-1}$, and the typical point-spread function in the $r$-band has a median full width at half maximum of $1.2''$–$1.5''$. The median $5\sigma$ depths are 23.3 AB mag in the $r$-band for DECaLS, 22.9 AB mag in the $r$-band for BASS, and 22.3 AB mag in the $z$-band for MzLS (see Table 4 of \citealt{dey_19}).


The bar strength is quantified using $A_{\rm 2}$, defined as the normalized amplitude of the $m = 2$ Fourier mode of the surface brightness distribution, which traces the bisymmetric (bar-like) component relative to the axisymmetric background. To estimate $A_{\rm 2}$, we use the Bar Image astro-Arithmometer (BarIstA; \citealt{lee_25}). For a detailed description of the computation of $A_{\rm 2}$, we refer the reader to Equation~13 of \citet{kim_24b} and related studies (\citealt{ohta_90, aguerri_98, laurikainen_02_2mass, buta_06, aguerri_09, durbala_09, li_11, athanassoula_13, diaz-garcia_16a, lee_25, kalita_26}).

\begin{figure*}[htb!]
\includegraphics[width=\textwidth]{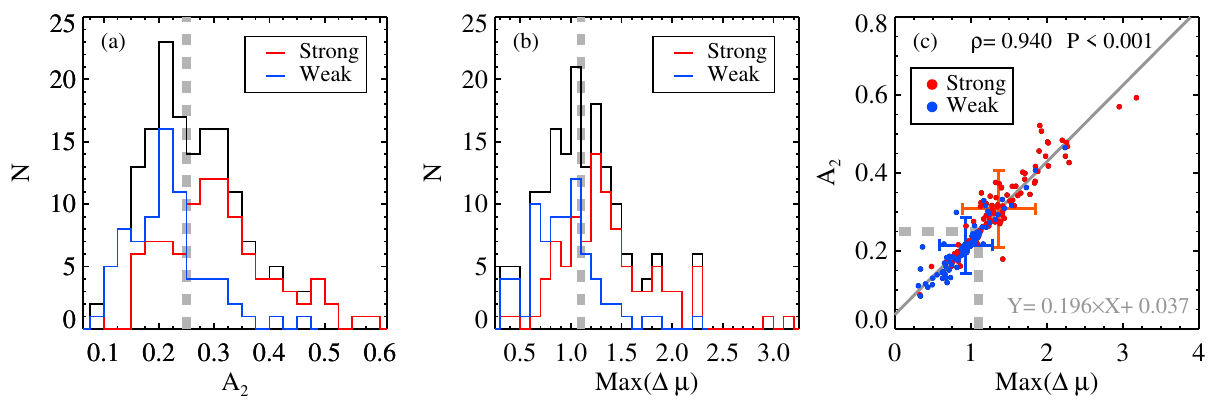}
\caption{(a): Distribution of bar strength, $A_2$, for strong (red) and weak (blue) bars classified by Galaxy Zoo DESI from \citet{geron_23}.
The gray dashed line indicates our division between strong and weak bars based on $A_2$.
(b): Same as (a), but for $\rm Max(\Delta \mu)$.
(c): Relation between $A_2$ and $\rm Max(\Delta \mu)$.
Error bars indicate the mean values with standard deviations for strong and weak bars classified by Galaxy Zoo DESI.}
\label{fig:hist_a2_maxmu}
\end{figure*}

\section{Are bar length, strength, and pattern speed related?} \label{sec:results}
\subsection{Separating strong and weak bars} \label{subsec:a2_rbar}


We present, in Figure~\ref{fig:hist_a2_maxmu}, the distributions of bar strength, $A_2$, and $\rm Max(\Delta \mu)$, the maximum difference between the surface brightness profiles along the major and minor axes within the bar region. $\rm Max(\Delta \mu)$ is a photometric proxy that characterizes the light deficit around the bar and has been shown to correlate strongly with bar length (\citealt{kim_16}). Numerical simulations indicate that $\rm Max(\Delta \mu)$ increases as barred galaxies evolve over time \citep{kim_16, ghosh_24b}, and this trend is also supported by observational studies 
\citep{kim_16, buta_17b, aguerri_23a, ghosh_24b, kim_25b}.
The strong and weak bars from \citet{geron_23} are shown separately in Figure~\ref{fig:hist_a2_maxmu}. 
\added{This classification is based on the Galaxy Zoo DESI vote fractions, which reflect visual impressions of bar brightness and length by Galaxy Zoo volunteers, whereas $A_2$ is an independent, quantitative measure of bar strength. The partial correspondence between the two is therefore expected, since visually prominent bars tend to have higher $A_2$ values. Comparing the two in Figure 1(a), we find general agreement between the Galaxy Zoo classification and the quantitative $A_2$ measure, despite being derived from fundamentally different methods.}
We find that strong and weak bars can be separated at $A_2 = 0.25$ and $\rm Max(\Delta \mu) = 1.1$, as shown by the gray dashed lines. 
While we adopt these values as thresholds to separate weak and strong bars, it should be noted that the two populations do not exhibit a clear-cut division and show some degree of overlap around these values.

\begin{figure*}[ht!]
\includegraphics[width=\textwidth]{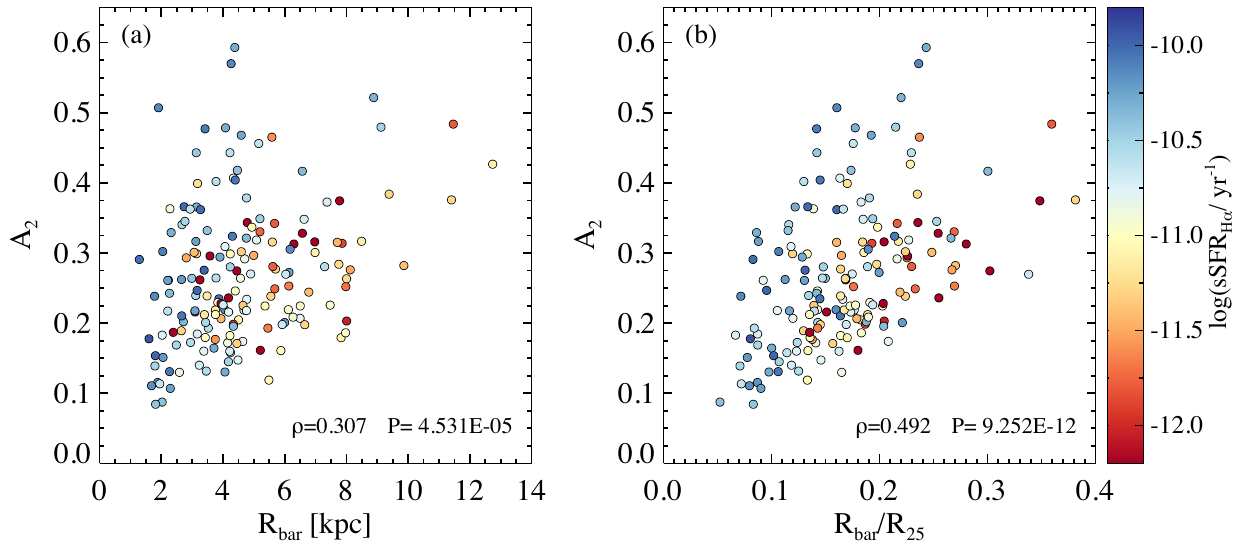}
\caption{
(a): Deprojected absolute bar length in kpc versus bar strength, $A_2$.  
(b): Relative bar length ($R_{\rm bar}/R_{25}$) versus $A_2$. \added{ Points are color-coded by the specific star formation rate, where the star formation rate is derived from H$\alpha$. The color scale is truncated for display purposes. The full range of $\log({\rm sSFR/yr^{-1}})$ in our sample is $-14.13$ to $-9.91$.}
Spearman's correlation coefficients are presented in the lower right corner of each panel.}
\label{fig:a2_rbar}
\end{figure*}

\begin{figure*}[ht!]
\includegraphics[width=\textwidth]{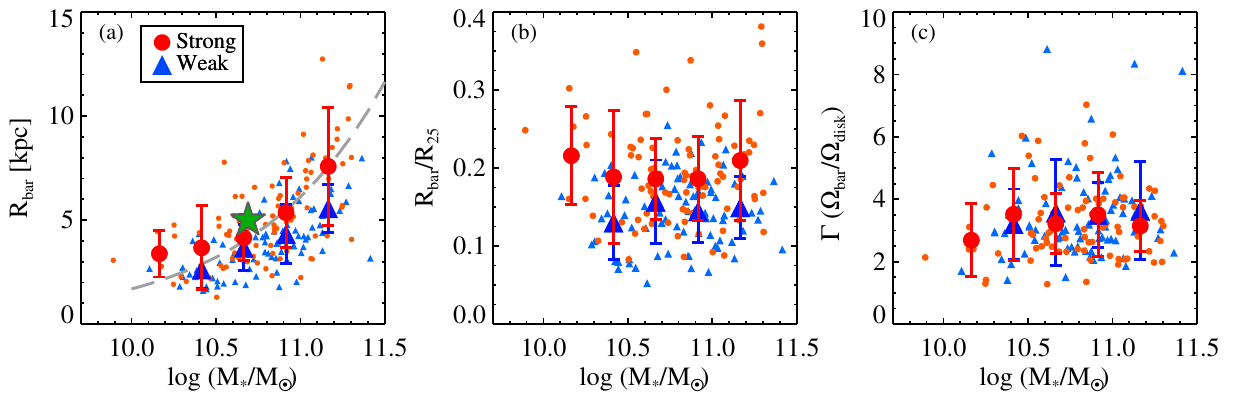}
\caption{(a): Galaxy stellar mass versus deprojected absolute bar length in kpc. Strong bars ($A_2 > 0.25$) are shown in red, while weak bars ($A_2 \leq 0.25$) are shown in blue. \added{Median values in each mass bin are indicated with large red circles for strong bars and large blue triangles for weak bars, while the error bars show the standard deviation within each bin.}
The green star denotes the Milky Way, with a bar length adopted from \citet{wegg_15} and a stellar mass of $5\times10^{10} M_{\odot}$.
The gray dashed line shows the bar length as a function of galaxy mass from \citet{erwin_19}, measured for nearby galaxies from the Spitzer Survey of Stellar Structure in Galaxies (\citealt{sheth_10, herrera_endoqui_15}).  
(b): Galaxy stellar mass versus relative bar length.
(c): Galaxy stellar mass and relative bar pattern speed.
}
\label{fig:mass_rbar_stwk}
\end{figure*}

We note that the definition of $A_2$ varies among studies, and the resulting values differ by a factor of two depending on the adopted definition (e.g., \citealt{ohta_90, athanassoula_13}). Therefore, caution is required when comparing $A_2$ values across different works. In this work, we estimate $A_2$ following the method described in \citet{athanassoula_13}.

A non-negligible fraction (25.9\%, 44/170) of \added{barred galaxies in our sample} have $A_2 < 0.2$. Although many studies adopt $A_2 \geq 0.2$ as the criterion for identifying barred galaxies (e.g., \citealt{rosas_guevara_20}), we find that approximately one quarter of the barred galaxies in our sample fall below this threshold. Even some \added{strong bars classified by Galaxy Zoo} have $A_2 < 0.2$ ($\sim 14\%,\ 14/97$).
\added{To investigate the origin of this discrepancy, we examine the $\rm Max(\Delta\mu)$ values for these 14 strongly barred galaxies with $A_2 < 0.2$ and find that they generally have lower $\rm Max(\Delta\mu)$ values compared to the rest of the strong bar sample. As $\rm Max(\Delta\mu)$ is derived independently of $A_2$, this \added{consistency} suggests that the low $A_2$ values reflect a physical property of these bars, namely a lower contrast relative to the surrounding disk and bulge light, rather than a measurement artifact. 
This indicates that the Galaxy Zoo classification and the quantitative bar strength indicators ($A_2$, $\rm Max(\Delta\mu)$) are sensitive to different aspects of the bar: the former reflects how prominent bars appear to volunteers in terms of brightness and length, whereas the latter capture the bar amplitude relative to the underlying disk and bulge.
Adopting a more relaxed criterion for bar identification ($A_2 \geq 0.15$) does not fully resolve this issue. A non-negligible fraction ($\sim 8.8\%$, 15/170) of barred galaxies in our sample still have $A_2 < 0.15$.
This suggests that bar fractions based on an $A_2$ threshold may differ systematically from those based on morphological classification, and that bar fractions should be compared between studies with caution.}

Figure~\ref{fig:hist_a2_maxmu}(c) shows a clear and tightly constrained relation between $A_2$ and $\rm Max(\Delta \mu)$, consistent with previous studies (\citealt{guo_19, kim_21}). Based on this tight correlation, we propose that $\rm Max(\Delta \mu)$ can serve as a proxy for bar strength. Since $A_2 = 0.25$ corresponds to $\rm Max(\Delta \mu) \approx 1.1$, $\rm Max(\Delta \mu)$ provides a computationally inexpensive and straightforward alternative for classifying bar strength, with $\rm Max(\Delta \mu) > 1.1$ indicating strong bars and smaller values indicating weak bars.

\begin{figure*}[ht!]
\includegraphics[width=\textwidth]{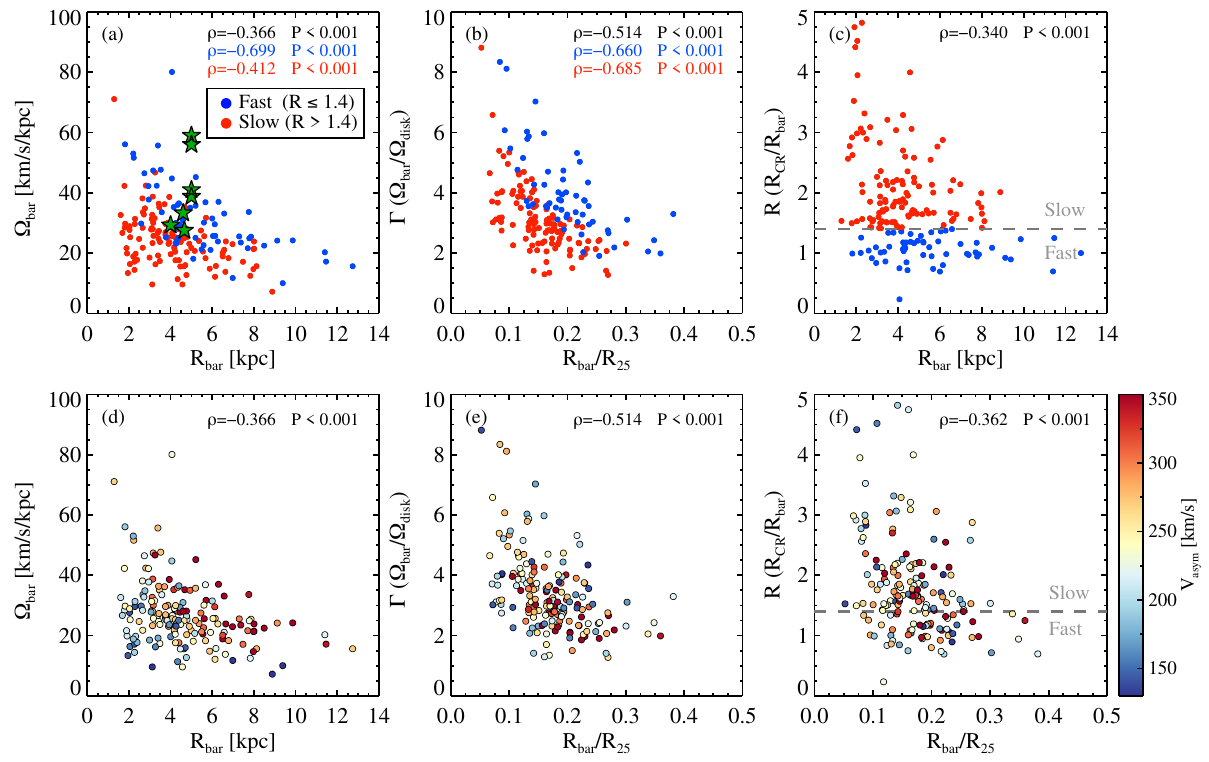}
\caption{
(a): Deprojected bar length ($R_{\rm bar}$) versus bar pattern speed ($\Omega_{\rm bar}$). Fast bars ($R_{\rm CR}/R_{\rm bar} \leq 1.4$) are shown in blue, while slow bars ($R_{\rm CR}/R_{\rm bar} > 1.4$) are shown in red. Spearman's correlation coefficients are indicated at the top right for the whole sample (black), fast bars (blue), and slow bars (red).  
The green stars represent the Milky Way, with bar lengths taken from the literature when available, otherwise adopted from \citet{wegg_15} and bar pattern speeds from various studies \citep{debattista_02b, antoja_14, wegg_15, portail_17a, sanders_19, clarke_22, li_22}.
(b): Relative bar length ($R_{\rm bar}/R_{\rm 25}$) versus relative bar pattern speed ($\Omega_{\rm bar}/\Omega_{\rm disk}$).  
(c): Deprojected bar length versus the bar rotation rate ($\mathcal{R}$).  
(d)–(e): Same as panels (a)–(b), but with each point color-coded by the galaxy asymptotic velocity. 
(f): Relative bar length and bar rotation rate.
}
\label{fig:rbar_speed}
\end{figure*}

\begin{figure*}[ht!]
\includegraphics[width=\textwidth]{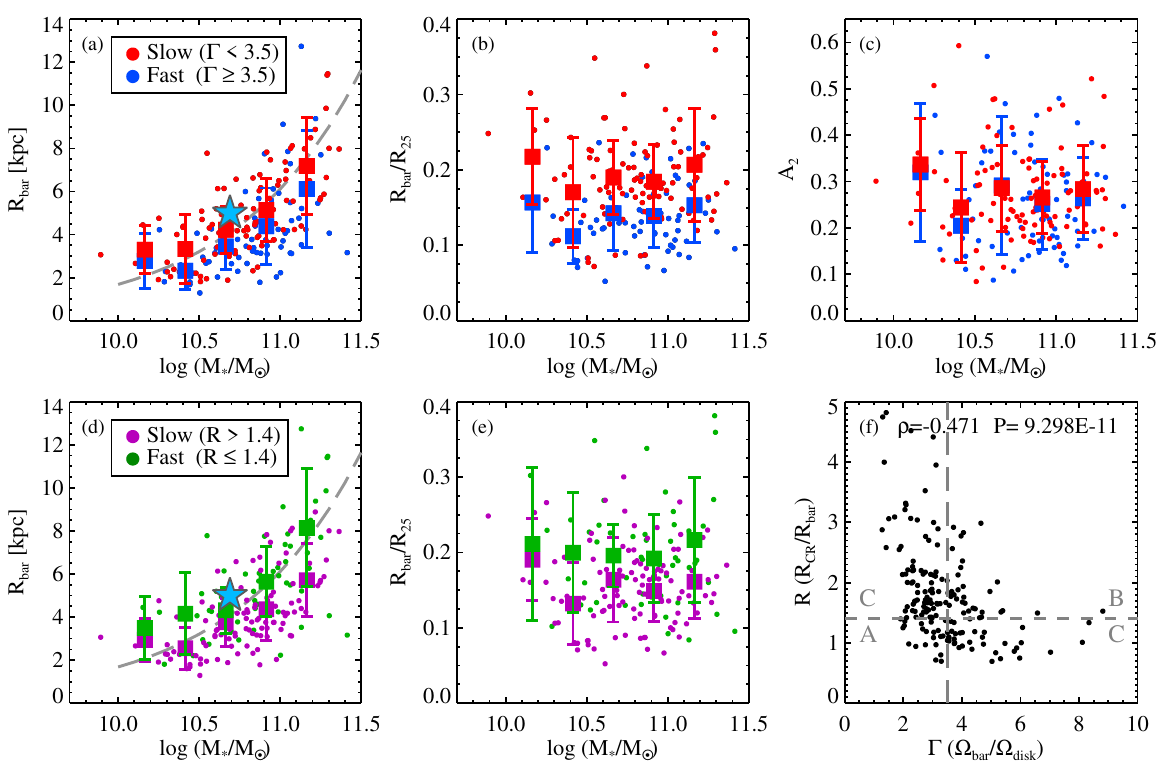}
\caption{(a): Galaxy stellar mass and absolute bar length in kpc. Fast bars ($\Gamma = \Omega_{\rm bar}/\Omega_{\rm disk} \geq 3.5$) are shown in blue, while slow bars ($\Gamma = \Omega_{\rm bar}/\Omega_{\rm disk} < 3.5$) are shown in red. 
The cyan star denotes the Milky Way as described in Figure 3.
The gray dashed line represents the bar length as a function of galaxy mass for nearby galaxies from \citet{erwin_19}. Median values are shown only when a mass bin contains more than three galaxies.  
(b): Galaxy stellar mass and relative bar length. 
(c): Galaxy stellar mass and bar strength.
(d): Galaxy stellar mass and bar length in kpc. Slow bars ($\mathcal{R}  > 1.4$) are plotted in purple, while fast bars ($\mathcal{R}  \leq  1.4$) are plotted in green. 
(e): Galaxy stellar mass and relative bar length.
(f): $\Gamma$ ($\Omega_{\rm bar}/\Omega_{\rm disk}$) and the bar rotation rate, $\mathcal{R}$.
\added{Galaxies for which the $\Gamma$- and $\mathcal{R}$-based classifications disagree are defined as Group A ($\Gamma$-slow but $\mathcal{R}$-fast) and Group B ($\Gamma$-fast but $\mathcal{R}$-slow). Galaxies for which the two classifications agree are referred to as Group C.}
}
\label{fig:mass_rbar_afs}
\end{figure*}

\subsection{Are longer bars stronger?} 

In order to examine whether longer bars are stronger, we plot bar length against bar strength in Figure~\ref{fig:a2_rbar}.
Bar length correlates positively with bar strength in both absolute ($R_{\rm bar}$) and normalized ($R_{\rm bar}/R_{25}$) measures, with Spearman correlation coefficients of $\rho = 0.31$ and $0.49$, respectively ($P < 10^{-4}$).
Data points are color-coded according to their \added{specific SFR (sSFR $\equiv$ SFR/$M_{*}$)}, where the SFR is estimated from H$\alpha$. We find that quiescent galaxies, with low \added{sSFRs}, tend to host weaker bars at a given bar length. This tendency becomes more evident in Figure~\ref{fig:a2_rbar}(b), where we examine bar strength as a function of relative bar length.

Properties of barred galaxies, in particular bar length, are known to correlate with galaxy mass (e.g., \citealt{diaz-garcia_16b, erwin_19, kim_21}). While accounting for mass effects is therefore essential, \added{the dependence of bar properties on gas content and environment has rarely been examined in a mass-controlled manner.} 
To disentangle the effects of galaxy mass from other galaxy properties, we plot bar length as a function of galaxy mass in Figure~\ref{fig:mass_rbar_stwk}. A more comprehensive analysis of how bar length correlates with other galaxy properties, including the correlation with stellar mass  (Figure~\ref{fig:pearson}), is presented in Appendix~A.
We classify bars with $A_{2} \leq 0.25$ as weak and those with $A_{2} > 0.25$ as strong, following the criteria established in Section~\ref{subsec:a2_rbar}.
Within each mass bin, strong bars are systematically longer in both absolute and relative terms. These results indicate that strong bars remain longer even after controlling for galaxy mass.
\added{We repeated this analysis using the Galaxy Zoo classification of strong and weak bars \citep{geron_23} instead of the $A_2$-based classification, and find qualitatively similar trends, confirming that our results are not sensitive to the specific bar strength classification adopted.}

\added{As an illustrative comparison, we also mark the Milky Way in Figure~\ref{fig:mass_rbar_stwk}, following the value from \citet{wegg_15}, and find that its bar falls above the mean bar length – stellar mass relation of \citet{erwin_19}. This is consistent with the possibility that the Milky Way hosts a relatively strong bar. 

Overall, our results show that longer bars are systematically stronger than shorter bars at fixed stellar mass, regardless of whether bar length is expressed in absolute or normalized terms.
}

\subsection{Are longer bars slower?} \label{sec:longer_slower}

Next, we explore whether longer bars are generally slower and whether this trend holds within each galaxy mass bin. The bar pattern speed is commonly characterized by the absolute pattern speed, $\Omega_{\rm bar}$, and the dimensionless ratio of the corotation radius to the bar radius, $\mathcal{R} \equiv R_{\rm CR}/R_{\rm bar}$ \citep{debattista_00}, where bars with $\mathcal{R} \leq 1.4$ are classified as fast and those with $\mathcal{R} > 1.4$ as slow. 
On theoretical grounds, a self-consistent bar must satisfy $\mathcal{R} \geq 1$ \citep{contopoulos_80a, athanassoula_92b}, since a bar cannot extend beyond its corotation radius. 
Estimating $\mathcal{R}$ involves determining both the corotation radius and the bar length, each with its own measurement uncertainties.
\added{In addition to $\mathcal{R}$, we adopt $\Gamma \equiv \Omega_{\rm bar}/\Omega_{\rm disk}$ \citep{jfont_17} as a complementary kinematic measure, which compares the bar angular frequency directly with that of the disk at $R_{25}$. Here $\Omega_{\rm disk}$ is derived from the rotation velocity estimated using Equation (1).
Figure~\ref{fig:mass_rbar_stwk}(c) shows $\Gamma$ as a function of stellar mass. At fixed mass, we find no significant difference in $\Gamma$ between strong and weak bars.}

\added{We next examine the relation between bar length and the rotational properties of bars ($\Omega_{\rm bar}$, $\Gamma$, and $\mathcal{R}$) in Figure~\ref{fig:rbar_speed}, where bars are classified as fast or slow following the classical $\mathcal{R}$-based criterion.}
We find that longer bars tend to have systematically lower $\Omega_{\rm bar}$ and $\Gamma$ (Figure~\ref{fig:rbar_speed}a,b), consistent with numerical simulations predicting that bars grow longer and rotate more slowly as galaxies evolve. Shorter bars span a wider absolute range of $\Omega_{\rm bar}$. However, when normalized by the mean within each bin, the standard deviations range from 0.28 to 0.42 with no systematic trend with bar length, indicating that the relative scatter in $\Omega_{\rm bar}$ is comparable across all bar lengths.

The lower panels of Figure~\ref{fig:rbar_speed} show the same relations as the upper panels, but with the data points color-coded by $V_{\rm asym}$. In panels (d,e), galaxies trace a diagonal sequence in the $\Omega_{\rm bar}$--$R_{\rm bar}$ plane rather than being randomly distributed, with galaxies of high $V_{\rm asym}$ preferentially occupying the upper envelope and those with low $V_{\rm asym}$ confined to the lower envelope. This segregation suggests that $V_{\rm asym}$, as a proxy for galaxy mass, acts as a second parameter governing bar properties, such that more massive galaxies host bars with higher pattern speeds at a given bar length. Compared to previous studies \citep{cuomo_20, garma-oehmichen_22}, our sample includes a larger fraction of short, slow bars - a population similarly reported by \citet{jfont_17} - which we attribute to our broader coverage of low-mass galaxies with low $V_{\rm asym}$.
\added{We find that $V_{\rm asym}$ correlates with stellar mass ($\rho = 0.59$, $P < 10^{-16}$), consistent with its use as a mass proxy, though with considerable scatter. We also examined the $\Omega_{\rm bar}$--$R_{\rm bar}$ relation color-coding the data points by stellar mass instead of $V_{\rm asym}$, and find a qualitatively similar segregation, further supporting this interpretation. We adopt $V_{\rm asym}$ here because it traces the total dynamical mass, including the contribution of the dark matter halo, rather than the stellar mass alone.}

\added{The population of short, slow bars is predominantly associated with low-mass galaxies. This may naturally arise from the shallower gravitational potentials and lower rotation velocities characteristic of low-mass systems, which lead to bars that form with intrinsically shorter length and lower pattern speed.}
This is consistent with \citet{jang_25} and \citet{Semczuk_24}, who further showed that such bars remain slow throughout their subsequent evolution.
 
Despite this general trend, considerable scatter persists in the $\Omega_{\rm bar}$--$R_{\rm bar}$ plane even within subsamples of fast or slow bars, or of high- or low-$V_{\rm asym}$ galaxies \added{(Figure 4a,d)}. This likely reflects the non-monotonic nature of bar evolution. \citet{jfont_17} showed, using simulated bars \citep{martinez-valpuesta_17}, that bars do not evolve along a simple trajectory in this plane but instead undergo transient fluctuations in both length and pattern speed while secularly drifting toward longer and slower configurations. Consistent with this, numerous simulations have found that bar strength, length, and pattern speed fluctuate over time \citep[e.g.,][]{weinberg_85, debattista_00, athanassoula_03, athanassoula_13, martinez-valpuesta_17, seo_19, dehnen_23}.

These physical trends are, however, not uniformly captured by all pattern speed diagnostics. In contrast to $\Omega_{\rm bar}$ and $\Gamma$, $\mathcal{R}$ shows the opposite trend. Longer bars tend to fall in the fast regime ($\mathcal{R} \leq 1.4$), as shown in Figure~\ref{fig:rbar_speed}(c,f). A fraction of our sample galaxies also exhibit $\mathcal{R} < 1$, which violates the theoretical requirement for a self-consistent bar and likely reflects measurement uncertainties or limitations in the assumptions underlying the estimation of $\mathcal{R}$.
 
To further examine this discrepancy, we compare bar length and strength as functions of stellar mass for fast and slow bars defined by both $\Gamma$ and $\mathcal{R}$ (Figure~\ref{fig:mass_rbar_afs}). 
\added{We additionally classify bars using $\Gamma$, with $\Gamma < 3.5$ defined as slow and $\Gamma \geq 3.5$ as fast, where the threshold approximates the sample mean ($\langle \Gamma \rangle = 3.44$), dividing the sample into roughly equal halves.}
When dividing the sample by $\Gamma$, slow bars ($\Gamma < 3.5$) \added{tend to have larger absolute bar lengths than fast bars at fixed stellar mass (Figure~\ref{fig:mass_rbar_afs}a), although the two populations show substantial overlap. The separation becomes clearer when bar length is normalized by galaxy size (Figure~\ref{fig:mass_rbar_afs}b). Slow bars have systematically larger $R_{\rm bar}/R_{25}$ than fast bars across most stellar-mass bins. These trends suggest} that the relation between bar length and pattern speed reflects an intrinsic physical connection rather than being solely driven by galaxy mass. The qualitative trends are robust to the choice of $\Gamma$ threshold, and remain unchanged for values in the range $\Gamma = 2.5$--4.0.
A consistent trend is found when dividing at the median $\Omega_{\rm bar} = 25~\mathrm{km\,s^{-1}\,kpc^{-1}}$, \added{although the difference in bar length is less pronounced. Unlike bar length, bar strength shows no similarly systematic separation between the slow- and fast-bar populations (Figure~\ref{fig:mass_rbar_afs}c), as will be discussed further in Section~3.4.}

In contrast, adopting the $\mathcal{R}$ criterion yields the opposite behavior. \added{Bars classified as fast ($\mathcal{R} \leq 1.4$) tend to be longer} than slow bars ($\mathcal{R} > 1.4$) at fixed stellar mass (Figure~\ref{fig:mass_rbar_afs}d). \added{This difference is also evident in the normalized bar length $R_{\rm bar}/R_{25}$ (Figure~\ref{fig:mass_rbar_afs}e), indicating that the trend is not simply a consequence of the mass--size relation of galaxies.} 
\added{One possible explanation is that, in galaxies where the corotation radius does not increase in proportion to the bar length, longer bars would yield smaller $\mathcal{R}$ and be classified as fast even when their pattern speed is relatively low -- as indicated by their declining $\Omega_{\rm bar}$ and $\Gamma$.}
\added{To further examine the apparent discrepancy between the $\mathcal{R}$- and $\Gamma$-based classifications, we directly compare the two quantities.}

\added{Figure~\ref{fig:mass_rbar_afs}(f) shows a moderate negative correlation between $\mathcal{R}$ and $\Gamma$, indicating that the two quantities are related on average. However, the scatter is substantial. Galaxies with similar $\mathcal{R}$ span a wide range of $\Gamma$, and vice versa, indicating that the two parameters are not interchangeable and instead trace distinct aspects of bar dynamics.}

This may reflect the different definitions of the two quantities. $\mathcal{R}$ depends on the inferred corotation radius and bar length, whereas $\Gamma$ compares angular frequencies.
\added{To identify which galaxies drive the scatter in Figure~\ref{fig:mass_rbar_afs}(f), we isolate bars for which the $\Gamma$- and $\mathcal{R}$-based classifications disagree: $\Gamma$-slow but $\mathcal{R}$-fast ($N = 21$; hereafter Group A) and $\Gamma$-fast but $\mathcal{R}$-slow ($N = 32$; hereafter Group B), together comprising 31\% of the sample. The remaining 117 galaxies, for which the two classifications agree, are hereafter referred to as Group C. Differences between groups are assessed using the Mann--Whitney $U$ test. Group A galaxies host longer and stronger bars than those in Group C (median $R_{\rm bar}/R_{25} = 0.24$ for Group A vs.\ $0.17$ for Group C, $P = 1\times10^{-8}$; median $A_2 = 0.32$ for Group A vs.\ $0.25$ for Group C, $P = 3\times10^{-4}$), while their normalized corotation radii ($R_{\rm CR}/R_{25}$) are statistically indistinguishable from Group C ($0.29$ for Group A vs.\ $0.31$ for Group C, $P = 0.74$). 
Their low $\mathcal{R}$ therefore appears to be driven primarily by their longer bars rather than by unusually small corotation radii, even though $\Gamma$ indicates slow pattern speeds. 
By contrast, Group B galaxies host short bars ($R_{\rm bar}/R_{25} = 0.12$ vs.\ $0.17$ for Group C, $P = 2\times10^{-10}$) together with a systematically smaller $R_{\rm CR}/R_{25}$ ($0.21$ vs.\ $0.31$, $P = 3\times10^{-7}$). Therefore, both quantities, rather than either alone, contribute to their classification as $\mathcal{R}$-slow. Only 7 of the 21 Group A galaxies have $\mathcal{R} < 1$, which formally violates the self-consistency requirement for a bar. Since the majority of Group A instead falls within the nominally physical range ($1 \leq \mathcal{R} \leq 1.4$), the disagreement with $\Gamma$ cannot be attributed primarily to unphysical or unreliable $\mathcal{R}$ measurements.}


We further suggest that the choice of diagnostic may matter when comparing observed and simulated bar pattern speeds. Observational studies employing $\mathcal{R}$ have often found a predominance of fast bars \citep[e.g.,][]{aguerri_15, cuomo_19b, guo_19}, whereas many simulations predict that bars gradually slow down through angular momentum exchange \citep[e.g.,][]{debattista_00, athanassoula_03, algorry_17, seo_19}, although the degree of slowdown depends on galaxy properties and halo structure. \added{Because $\mathcal{R}$ depends on the bar length, which is defined differently across studies and between observations and simulations \citep[e.g.,][]{frankel_22}, part of this discrepancy may reflect how $\mathcal{R}$ is measured rather than the intrinsic pattern speed. Since the definition of $\Gamma$ does not involve the bar length, comparing $\Gamma$ between observations and simulations would provide a complementary test.}

\subsection{Decoupling between bar strength and pattern speed}

We next examine whether a direct coupling exists between bar strength ($A_{2}$) and pattern speed ($\Omega_{\rm bar}$) within each stellar mass bin.
\added{Figure~\ref{fig:mass_rbar_afs}(c) shows substantial overlap between the slow- and fast-bar populations, with no systematic difference in $A_2$ within the stellar-mass bins.} These results suggest that, although numerical simulations predict a clear dynamical link between increasing bar strength and decreasing pattern speed, this relation is not clearly evident in our observational sample when controlling for galaxy stellar mass.

The apparent lack of a relation between $\Omega_{\rm bar}$ and $A_{2}$ in our observational sample contrasts with predictions from numerical simulations and, therefore, warrants further discussion. Even in numerical simulations, the bar length, strength, and pattern speed exhibit significant fluctuations due to interactions with spiral arms, buckling instability, regrowth, etc., although they generally evolve toward longer, stronger bars with decreasing pattern speeds. Furthermore, as will be discussed in Sections 4 and 5, gas content and environmental factors can also influence bar properties, including both the initial pattern speed at bar formation and its subsequent slowdown, which may contribute to the lack of a clear relation between bar pattern speed and strength \citep[e.g.,][]{athanassoula_13, kodama_26xx}.

\section{Effect of gas on bar properties}
\label{sec:gas_fraction}

\subsection{Gas fraction and bar properties}

\begin{figure*}[ht!]
\includegraphics[width=\textwidth]{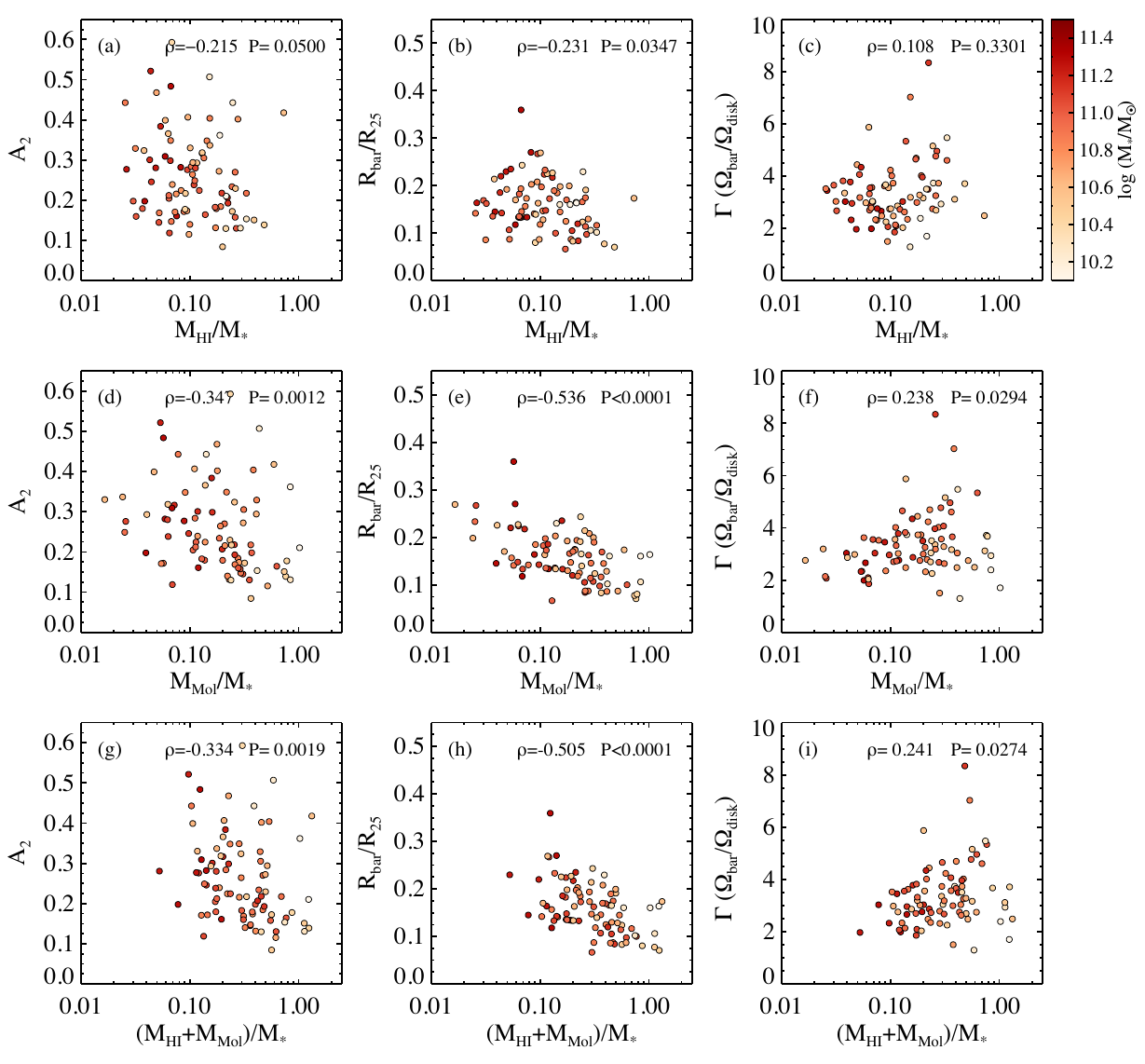}
\caption{
The top panel presents bar strength, and relative bar length, relative bar pattern speed, as a function of \ion{H}{1} gas fraction ($M_{\mathrm{H\,I}}/M_{*}$). The \ion{H}{1} mass is taken from the \ion{H}{1}-MaNGA survey (\citealt{masters_19,stark_21}).
The middle panel shows bar properties as a function of molecular gas fraction ($M_{\rm Mol}/M_{*}$). 
The molecular gas mass is obtained from \texttt{Pipe3D} version 3.1.1 (``\texttt{log\_Mass\_gas}'', \citealt{sanchez_22}), where it is estimated from dust extinction.
The bottom panel presents bar properties as a function of total gas fraction $(M_{\mathrm{H\,I}}+M_{\rm Mol})/M_{*}$.
Galaxies are color-coded by their stellar mass.
}
\label{fig:fgas_slp}
\end{figure*}

\begin{figure*}[ht!]
\includegraphics[width=\textwidth]{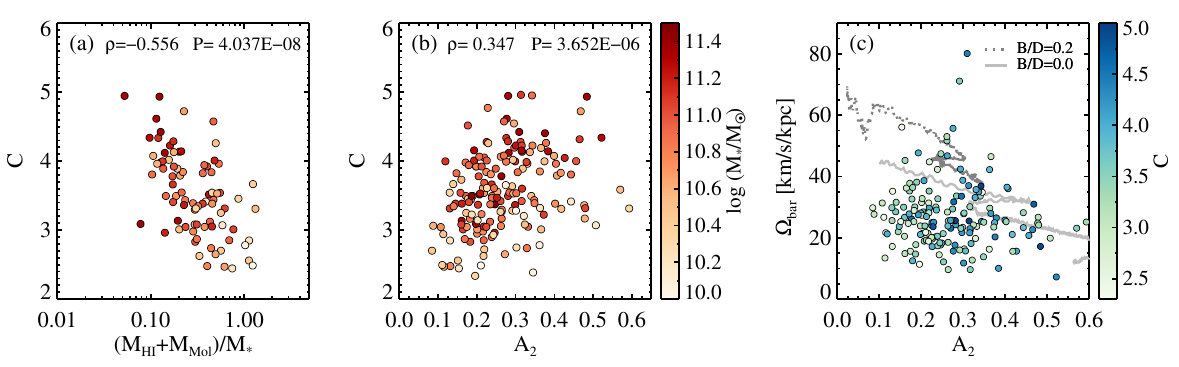}
\caption{
(a): Total gas fraction and concentration index, $C$. The total gas mass is computed as the sum of the \ion{H}{1} and molecular gas components.
(b): Bar strength and concentration index. Galaxies are color-coded by stellar mass.
(c): Bar strength and bar pattern speed, color-coded by concentration index. Gray curves show evolutionary tracks from numerical simulations by \citet{jang_23}. Two models with bulge-to-disk mass ratios ($B/D = 0.0$ and $0.2$) are overplotted, with the upper-left endpoints corresponding to 0.5~Gyr and the lower-right endpoints to 8~Gyr.
}
\label{fig:fgas_c}
\end{figure*}

The gas content of a galaxy also significantly affects the formation and evolution of bars (e.g., \citealt{bournaud_05b, villa_vargas_10, athanassoula_13, seo_19, beane_23}). In particular, gas can influence both the growth and dynamical evolution of bars through angular momentum exchange and central mass buildup. In this section, we examine the relationship between various gas components and bar properties. Figure~\ref{fig:fgas_slp} presents bar strength, length, and pattern speed as a function of atomic, molecular, and total gas fractions.

To estimate the atomic gas fraction relative to the galaxy stellar mass ($M_{\mathrm{H\,I}}/M_{*}$), we adopt \ion{H}{1} masses from the \ion{H}{1}-MaNGA survey \citep{masters_19, stark_21}. Cross-matching our primary sample with the \ion{H}{1}-MaNGA catalog and applying the selection criteria described in Section~2 yields a final sample of 84 galaxies. 
The top panel of Figure~\ref{fig:fgas_slp} shows the relation between $M_{\mathrm{H\,I}}/M_{*}$ and the corresponding bar properties.
The middle panel of Figure~\ref{fig:fgas_slp} shows the relation between molecular gas fraction ($M_{\rm Mol}/M_{*}$) and bar properties. Molecular gas masses are taken from the MaNGA \texttt{Pipe3D} value-added catalog (version 3.1.1; \citealt{sanchez_22}). Specifically, we use the 
``\texttt{log\_Mass\_gas}'' parameter, which provides molecular gas masses inferred from dust extinction (see Section~5.3.5 of \citealt{sanchez_22} for details). The bottom panel of Figure~\ref{fig:fgas_slp} shows the total gas fraction, defined as the sum of the atomic and molecular components, $(M_{\mathrm{H\,I}}+M_{\rm Mol})/M_{*}$.

Our results show statistically significant negative correlations between gas fraction and both bar strength and bar length, though with considerable scatter. This suggests that gas content is one of several factors regulating bar evolution rather than the sole driver. Notably, the correlations with bar length are systematically stronger than those with bar strength across all gas components, suggesting a tighter coupling between gas content and bar length. Among the different gas components, molecular gas fraction shows the strongest correlations ($\rho = -0.347$, $P = 0.001$ for bar strength; $\rho = -0.536$, $P < 0.001$ for bar length), followed by the total gas fraction, whereas $\mathrm{H\,I}$ gas fraction exhibits weaker and in some cases marginally significant correlations.
These findings are consistent with predictions from numerical simulations (e.g., \citealt{athanassoula_13, seo_19, beane_23}) and align with previous observational studies reporting a negative correlation between bar length and atomic gas content \citep{zhou_21}. We extend this relation to molecular and total gas fractions, finding a consistent trend across all gas phases. This supports the interpretation that a high gas fraction plays a key role in suppressing bar growth, thereby contributing to the prevalence of weaker and shorter bars in gas-rich galaxies.

Interestingly, bar length and strength exhibit different dependencies on atomic and molecular gas fractions. Although both gas components respond to the same underlying gravitational potential, their dynamical behavior may differ because of their distinct physical conditions. In barred potentials, hydrodynamical simulations have shown that gas can lose energy and angular momentum, thereby driving radial inflow along the leading edges of bars (e.g., \citealt{athanassoula_92b, Regan_99, Maciejewski_02, kim_w_12a, sellwood_14_rev, sormani_15b, fragkoudi_16}).
Molecular gas, which is dynamically colder and more dissipative than the more diffuse atomic component, is likely to respond more efficiently to non-axisymmetric perturbations. Consistent with this, observations show that barred galaxies generally have enhanced central concentrations of molecular gas (e.g., \citealt{sakamoto_99, sheth_05, yu_22b}), suggesting that angular momentum is redistributed more efficiently in the cold molecular gas. In addition, gas, having a lower velocity dispersion than stars, preferentially excites high-$m$ modes through swing amplification, thereby suppressing the growth of the bar-forming $m=2$ \citep{seo_19}.
We find that the molecular gas fraction exhibits stronger anti-correlations with bar length and strength than the atomic gas fraction, indicating a stronger observational link between the molecular component and bar properties. Furthermore, the correlations observed with the total gas fraction likely reflect this tighter coupling with the molecular component, as the molecular gas fraction appears to be the primary driver of the trends seen in the combined gas budget.

While we find a link between gas fraction and bar length and strength, we find only a weak and marginally significant correlation between gas content ($M_{\rm Mol}/M_*$ and $(M_{\rm H\,I}+M_{\rm Mol})/M_*$) and $\Gamma$ (Figure~\ref{fig:fgas_slp}). No significant correlation is found between gas fraction and either $\Omega_{\rm bar}$ or $\mathcal{R}$.
Several gas-rich galaxies exhibit relatively fast bars in Figure~\ref{fig:fgas_slp}(c), (f), and (i), consistent with simulations \cite[e.g.,][]{friedli_93, villa_vargas_10, athanassoula_13, beane_23}, suggesting that gas can delay the slowdown process, allowing these bars to remain fast-rotating for an extended period.
In contrast, gas-rich galaxies with low pattern speeds in the same panels are mostly low-mass systems, indicating that these bars may have been born slow \citep{Semczuk_24, jang_25}. Overall, the observed variety of bar pattern speeds in gas-rich galaxies appears to reflect both intrinsic formation properties and the moderating influence of gas on bar slowdown.

\begin{figure*}[ht!]
\includegraphics[width=\textwidth]{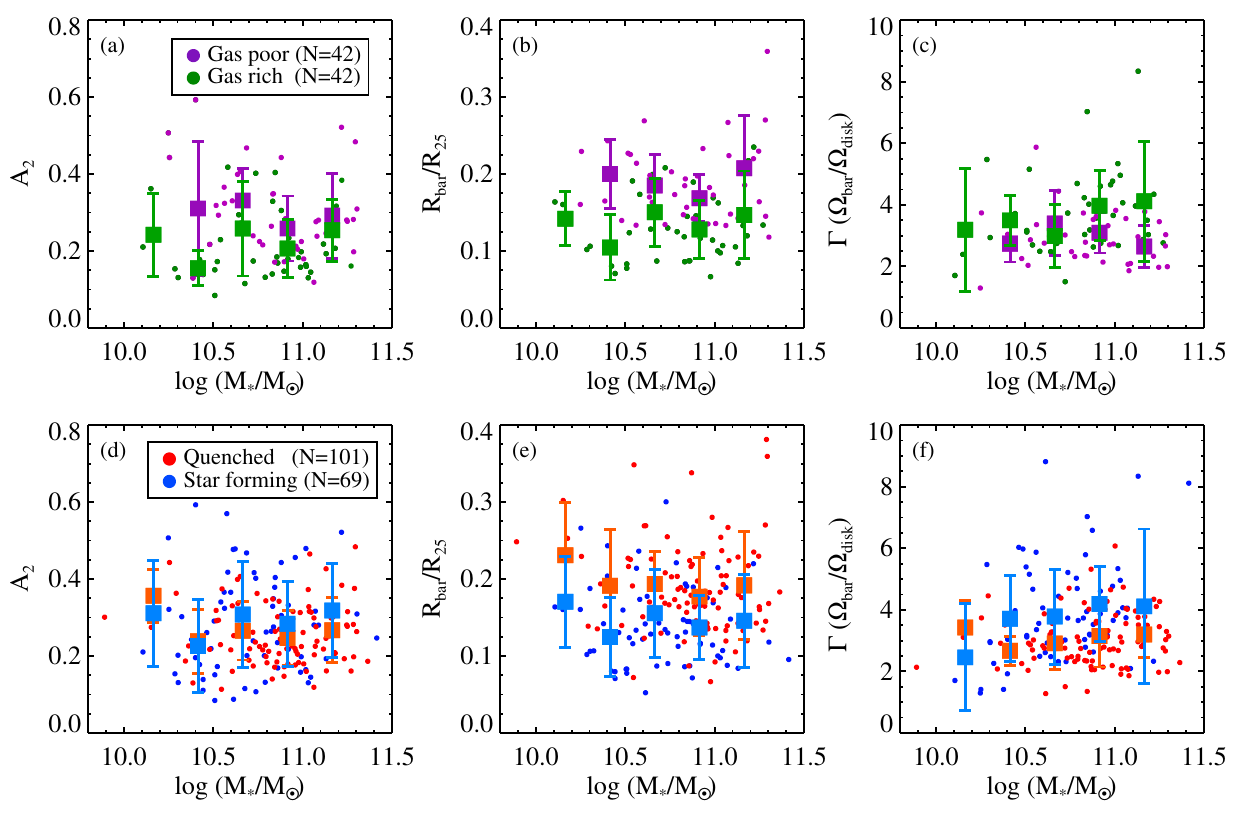}
\caption{ 
Galaxy stellar mass and
(a): bar strength,
(b): relative bar length, and
(c): relative bar pattern speed.
Galaxies are classified as gas-rich (green) or gas-poor (purple) based on their offset from the stellar mass--total gas fraction relation fitted to our H\,{\sc i}-detected sample, $\log[(M_{\rm H\,I}+M_{\rm Mol})/M_*] = -0.59\log(M_*/M_\odot) + 5.86$. Galaxies lying above/below this relation are classified as gas-rich and gas-poor, respectively.
Median values are plotted only when a mass bin contains more than three galaxies.
(d):–(f): The same as (a)–(c), but for quenched and star-forming galaxies. Galaxies are classified as quenched or star-forming according to the criteria of \citet{belfiore_18}.
}
\label{fig:mass_slp}
\end{figure*}

\subsection{CMC and gas content}\label{subsec:cmc_gas}

Two main scenarios have been proposed to explain how gas hinders bar growth, though the relative importance of each remains an open question \citep[e.g.,][]{berentzen_07, fragkoudi_25}. In the first scenario, bar strengthening requires the efficient loss of angular momentum, a process that is impeded by gas exerting a positive torque on the bar \citep{bournaud_05b, beane_23}. In the second scenario, bar-driven gas inflows lead to the formation of a central mass concentration (CMC), which enhances the central gravitational potential and results in a systematically weaker bar \citep[e.g.,][]{athanassoula_05b}, although the efficiency of this process depends sensitively on the mass and compactness of the CMC \citep{shen_04}.

To investigate these effects further, we examine the relationships among gas fraction, stellar CMC, and bar strength. As an indicator of the CMC, we adopt the concentration index, $C$, which is defined as

\begin{equation}
C = 5 \log_{10}\left( \frac{r_{80}}{r_{20}} \right),
\end{equation}
where $r_{80}$ and $r_{20}$ are the radii enclosing 80\% and 20\% of a galaxy's total luminosity, respectively.

Figure~\ref{fig:fgas_c} illustrates the relationship between gas fraction and the CMC. Gas fraction and $C$ exhibit a moderate, statistically significant negative correlation (Spearman $\rho = -0.556$, $P = 4.037\times 10^{-8}$), implying that barred galaxies with higher gas content are less centrally concentrated.  
Figure~\ref{fig:fgas_c}(b) shows the concentration index as a function of bar strength. We find a modest positive correlation between the two quantities (Spearman $\rho = 0.347$, $P = 3.652\times 10^{-6}$), indicating that more centrally concentrated galaxies tend to host slightly stronger bars. However, the direction of causality is unclear, as stronger bars are also expected to drive more efficient gas inflows toward the center, thereby building up the CMC \citep[e.g.,][]{athanassoula_92b, shen_04}. These results are nevertheless consistent with observational findings that longer and stronger bars are generally found in earlier-type and bulge-dominated galaxies \citep{elmegreen_85, martin_95, erwin_05_bar, laurikainen_07, menendez_delmestre_07, aguerri_09, gadotti_11, kim_14, diaz-garcia_16a, kruk_18}.

We note, however, that the concentration index $C$ (based on $r_{20}$) may not directly trace the CMC on sub-kpc scales that is expected to affect bar evolution, often adopted in numerical simulations. To examine this, we repeated the analysis using more centrally defined quantities ($r_5$ and $r_1$, defined as the radii enclosing 5\% and 1\% of the total light, respectively). While the correlations become weaker in terms of Spearman $\rho$, they remain statistically significant ($P < 10^{-4}$), indicating that the trends are robust.
The positive correlation between $C$ and $A_2$ likely reflects the influence of bulges and bar-driven secular evolution on central light concentration, rather than the compact central mass expected to weaken bars.
Moreover, the definition of $C$ using $r_{20}$ may be partially affected by bar light itself, introducing a degree of coupling between the two quantities. The observed trend therefore more naturally reflects co-evolution than a causal suppression of bars by CMC.  Taken together, although CMC has often been suggested to weaken bars, our results indicate that galaxies with higher $C$ can still host stronger bars, which  suggests that bar weakening cannot be explained solely by the presence of a stellar CMC.

We examine the distribution of galaxies in the $\Omega_{\rm bar} - A_{2}$ plane in Figure~\ref{fig:fgas_c}(c), with data points color-coded by the $C$. Our results show no clear trend in the $\Omega_{\rm bar} - A_{2}$ space across different concentration indices. This apparent lack of correlation can be understood in the context of recent numerical studies. Simulations have shown that galaxies with more massive and compact bulges tend to form bars with higher pattern speeds (\citealt{kataria_18, jang_23, zheng_26xx}), but \citet{zheng_26xx} further demonstrated that bars in such systems experience more rapid deceleration. Two grey curves in Figure~\ref{fig:fgas_c}(c) illustrate the evolutionary tracks from \citet{jang_23}, with the upper-left endpoints corresponding to 0.5 Gyr and the lower-right endpoints to 8 Gyr, indicating that bar evolution generally proceeds from the upper left to the lower right in this plane.

As bars evolve, they become stronger and slow down, implying that a galaxy’s position in the $\Omega_{\rm bar} - A_{2}$ plane depends primarily on its evolutionary stage. Gas contents and bulge properties strongly influence $\Omega_{\rm bar}$ during the initial formation phase (\citealt{jang_23, zheng_26xx}), but their impact diminishes during secular growth, when disk dynamics dominate the evolution. Consequently, even if $C$ is used as a proxy for bulge mass and compactness, a clear correlation in the $\Omega_{\rm bar} - A_2$ plane may not be evident if the sample includes galaxies at different stages of secular evolution. Our results are consistent with this interpretation, as no distinct trend is observed across different concentration indices.

We note that $C$ used here is based solely on stellar light and does not account for the gaseous component, as spatially resolved gas observations are not available for our full sample. Incorporating the gas mass distribution when computing the central concentration would provide a more complete characterization of the CMC and enable a more direct comparison with numerical simulations.

\subsection{Gas content and bar properties at fixed stellar mass}

\added{Gas fraction is known to anti-correlate with galaxy stellar mass \citep[e.g.,][]{catinella_10, catinella_18, saintonge_11a}. For this analysis, we further restrict our sample to galaxies with H\,{\sc i} detections, since H\,{\sc i} data are not available for the full sample. We find that, at fixed stellar mass, our galaxies typically have higher total gas fractions than the average  of the xGASS population \citep[][their Table 2]{catinella_18}, which is expected since only H\,{\sc i}-detected galaxies are included. To classify galaxies as relatively gas-rich or gas-poor within each mass bin, we fit a linear relation between galaxy stellar mass and total gas fraction to our H\,{\sc i}-detected sample, and obtain $\log\left[(M_{\mathrm{H\,I}}+M_{\rm Mol})/M_{*}\right] = -0.59\log(M_*/M_\odot) + 5.86$. We classify galaxies above/below this fitted relation as gas-rich and gas-poor, respectively.}

Figure~\ref{fig:mass_slp} compares gas-rich and gas-poor galaxies \added{in the top panels}, and quenched and star-forming systems following the classification of \citet{belfiore_18}, \added{in the bottom panels}, to assess how gas content influences bar properties at fixed stellar mass.
In our sample, gas-poor galaxies are predominantly found among massive systems ($\log(M_{*}/M_\odot) > 10.5$). 
At a given stellar mass, bars in gas-rich galaxies are generally weaker and shorter than those in gas-poor galaxies, though with considerable scatter and overlap between the two populations. Moreover, in the high-mass regime ($\log(M_{*}/M_\odot) > 10.8$), bars in gas-rich galaxies tend to rotate slightly faster, although this trend should be interpreted with caution given the small number of galaxies in this bin.
A similar trend is seen in Figure~\ref{fig:fgas_slp}(i), where only massive, gas-rich galaxies exhibit relatively high bar pattern speeds. 
\added{We confirmed that these trends are robust to the choice of classification scheme. In addition to our fiducial classification based on the mass-dependent gas fraction relation, we also tested classifying galaxies using absolute total gas fraction thresholds, $f_{\rm gas} \equiv (M_{\rm HI}+M_{\rm Mol})/M_{*}$, ranging from 0.2 to 0.5. The resulting trends in bar length, strength, and pattern speed remain qualitatively consistent across this range. However, towards the extremes of this range (i.e., thresholds of 0.2 or 0.5), the difference in $A_2$ between the gas-rich and gas-poor populations becomes only marginal.}

Interestingly, when dividing the sample into quenched and star-forming galaxies, we find that star-forming galaxies do not systematically host weaker bars. Nevertheless, bars in star-forming galaxies are generally shorter and rotate faster, except in the lowest stellar mass bin. However, given the limited number of galaxies in the lowest mass bin, this result should be interpreted with caution, and a larger sample extending to lower stellar masses will be needed to determine whether this trend is robust.

Overall, our results are broadly consistent with numerical simulations, which predict that bars in gas-rich galaxies tend to remain relatively weaker, shorter, and faster (e.g., \citealt{athanassoula_13, seo_19}).
The main exception is that star-forming galaxies, which are generally expected to be more gas-rich, tend to host stronger bars in the high-mass bins. One possible explanation is the enhanced star formation near the bar ansae, the luminous overdensities at the ends of bars. Star formation near the bar ansae produces young, luminous stellar populations that enhance the optical luminosity contrast along the bar, in turn systematically elevating $A_2$ measurements in optical images and producing apparently stronger bars in star-forming galaxies.
Supporting this interpretation, ansae are predominantly found in earlier-type barred galaxies (SB0–SBb), occurring in $\sim$40\% of SB0 galaxies, but become rare in later morphological types \citep{martinez-valpuesta_07}. Moreover, bars with ansae have been shown to be stronger than those without \citep{martinez-valpuesta_07}. Indeed, in Figure~\ref{fig:a2_rbar}, we find that at a fixed bar size, star-forming galaxies tend to exhibit stronger bars, consistent with the interpretation that star formation near ansae may bias optical bar strength estimates upward.

\section{Environmental effects on bar properties} \label{sec:env}

\subsection{Bar pattern speeds}
\begin{figure*}[ht!]
\includegraphics[width=\textwidth]{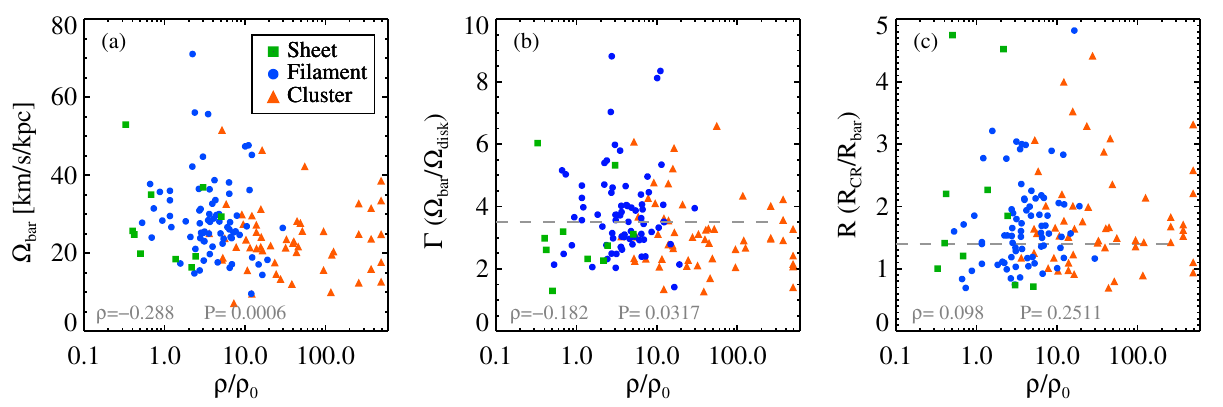}
\caption{
(a): Average local density within 1 Mpc ($\rho/\rho_0$) and bar pattern speed ($\Omega_{\rm bar}$). Galaxies in sheets, filaments, and clusters are plotted in green, blue, and orange, respectively, classified following \citet{hahn_07}.
(b): Same as (a), but showing the relative bar pattern speed ($\Omega_{\rm bar}/\Omega_{\rm disk}$).
(c): Same as (a), but showing the rotation rate, $\mathcal{R}$.
$\rho/\rho_0$ is taken from GEMA-VAC, where
$\rho_0 = 7.16 \times 10^{10}\,M_{\odot}\,h^{-1}(\mathrm{Mpc/h})^{-3}$.
}
\label{fig:den_speed}
\end{figure*}

\begin{figure*}[ht!]
\includegraphics[width=\textwidth]{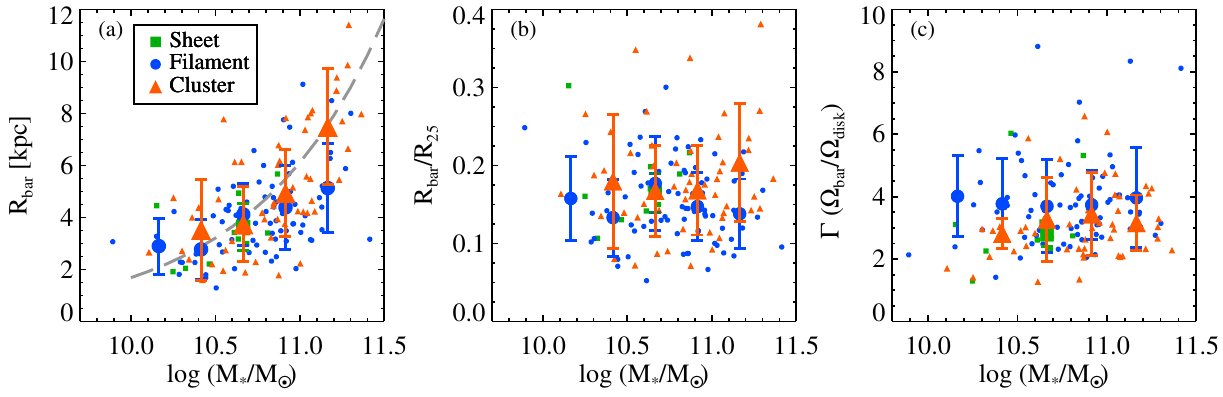}
\caption{
(a): Galaxy stellar mass and absolute bar length. Galaxies are classified into sheets, filaments, and clusters following \citet{hahn_07}, using environmental information from GEMA-VAC (\citealt{argudo-fernandez_15,wang_16}). The grey dashed line shows the bar length as a function of galaxy mass (\citealt{erwin_19}) for nearby galaxies.
(b): Galaxy stellar mass and relative bar length.
(c): Galaxy stellar mass and relative bar pattern speed ($\Omega_{\rm bar}/\Omega_{\rm disk}$).
}
\label{fig:mass_rbar_env}
\end{figure*}

On large scales, galaxies are distributed in a web-like structure known as the cosmic web, comprising voids, sheets, filaments, and clusters (\citealt{delapparent_86, geller_89, bond_96, hahn_07}). We characterize galaxy environments using the Galaxy Environment for MaNGA Value-Added Catalog (GEMA-VAC, version 2.0.2; \citealt{argudo-fernandez_15, etherington_15, wang_16}). Galaxies are assigned to cosmic-web environments based on the eigenvalues of the tidal tensor provided in GEMA-VAC, following the classification scheme of \citet{hahn_07}. Average local densities \added{within 1Mpc} ($\rho/\rho_0$) are also adopted from GEMA-VAC (``\texttt{den1}''). Out of the 170 galaxies in our sample, tidal tensor eigenvalues are available for 139 galaxies, comprising 54 in clusters, 75 in filaments, and 10 in sheets, with no galaxies located in voids.

We plot the average local density against $\Omega_{\rm bar}$, $\Gamma$, and $\mathcal{R}$ in Figure~\ref{fig:den_speed}. 
\added{We note that this classification is based on the topology of the tidal tensor (i.e., whether matter is collapsing along zero, one, two, or three directions, corresponding to voids, sheets, filaments, and clusters, respectively) rather than local density itself. Consequently, galaxies in different cosmic-web environments can span overlapping ranges of $\rho/\rho_0$, as seen in Figure~\ref{fig:den_speed}. In particular, cluster and filament galaxies show substantial overlap in local density, despite being structurally distinct according to the tidal tensor classification.}

While slow bars (low $\Omega_{\rm bar}$ and $\Gamma$) are present across all environments, fast-rotating bars are \added{preferentially found in} low- and intermediate-density regions (Figure~\ref{fig:den_speed} a,b). It is important to note that bars in low-density regions are not systematically faster than those in high-density regions. 
\added{Rather, the high-$\Omega_{\rm bar}$ and high-$\Gamma$ populations become increasingly rare toward higher local densities.}

\added{In contrast, $\mathcal{R}$ shows no significant dependence on local density ($\rho = 0.098$, $P = 0.251$; Figure~\ref{fig:den_speed}c), and $\mathcal{R}$-fast bars span a broad range of environments.
As shown in Section 3.3, the $\mathcal{R}$- and $\Gamma$-based classifications disagree for 31\% of the sample, so the two quantities are not interchangeable. Therefore, the different environmental trends seen in Figure~\ref{fig:den_speed}(b) and (c) may reflect differences between the two diagnostics rather than a contradiction between the results.}

Our results are consistent with \citet{puczek_26} \added{who similarly report slower bar rotation in high-density environments.}
At fixed galaxy mass, the median $\Gamma$ of cluster bars tends to be lower than that of filament bars across most mass bins, though with considerable overlap between the two populations. \added{The Kolmogorov–Smirnov (KS) test} nonetheless confirms that the overall distributions differ significantly ($D = 0.304$, $P = 0.005$; 
Figure~\ref{fig:mass_rbar_env}c).

Recently, using N-body simulations, \citet{zheng_25a} found that tidally induced bars and bars formed spontaneously in cold or warm disks exhibit no significant difference in their pattern speeds. In contrast, hot disks, which can form bars only via external perturbations, host slow bars (low $\Omega_{\rm bar}$). \citet{zheng_25a} noted that the low pattern speeds in hot disks are not inherently due to the formation mechanism itself, but rather reflect the internal properties of the host galaxy. Supporting this view, cosmological zoom-in simulations further suggest that baryon dominance in the inner regions influences bar pattern speeds, with less baryon-dominated galaxies tending to host slower bars (\citealt{fragkoudi_21, fragkoudi_25, merrow_26}).
Although we cannot determine whether the slow bars in cluster environments reside exclusively in hot disks or in less baryon-dominated galaxies, the overall trends are qualitatively consistent with the predictions of \citet{zheng_25a}, \citet{fragkoudi_21, fragkoudi_25} and \citet{merrow_26}. 
In any case, our results indicate that fast-rotating bars (high $\Omega_{\rm bar}$ and $\Gamma$) are preferentially found in low- to intermediate-density environments, whereas slow bars (low $\Omega_{\rm bar}$ and $\Gamma$) are present across all environments, suggesting that the absence of fast bars in high-density regions drives the observed difference in the median bar pattern speed between cluster and filament environments.

As discussed in Section~\ref{sec:gas_fraction}, gas fraction may influence bar pattern speed. We examined whether galaxies with low bar pattern speeds preferentially have higher gas fractions, but our results suggest no strong correlation between $\Omega_{\rm bar}$ and gas fractions. 
However, the number of galaxies with available measurements for both local density and gas fraction is insufficient to draw any firm conclusions. A larger, more complete dataset will therefore be required to investigate this further. 

\subsection{Bar length}
Next, we examine whether bar length depends on the environment. To isolate environmental effects from those of galaxy mass, we plot absolute and relative  bar lengths as a function of galaxy stellar mass in Figure~\ref{fig:mass_rbar_env}(a) and (b). At fixed stellar mass, bars in clusters are on average comparable to or slightly longer than those in filaments, though the difference in absolute bar length is not statistically significant (KS test: $D = 0.229$, $P = 0.063$). The relative bar length $R_{\rm bar}/R_{25}$ is also slightly larger in cluster galaxies than in filament galaxies ($D = 0.247$, $P = 0.035$). With only 10 galaxies in sheets and none in voids, robust conclusions for these environments are not possible. Overall, cluster galaxies tend to host comparable or slightly longer bars than those in filament environments, though the effect is modest.

In general, early-type galaxies are more frequently found in clusters (the morphology–density relation; e.g., \citealt{dressler_80, goto_03, vanderwel_07, bamford_09}). Since early-type galaxies tend to host longer bars \citep{elmegreen_85, martin_95, erwin_05_bar, laurikainen_07, menendez_delmestre_07, diaz-garcia_16a}, it may seem natural that cluster galaxies have longer bars. Notably, however, within individual mass bins, bars in cluster galaxies are comparable to or slightly longer than those in filaments.

Filaments play a critical role in pre-processing, as \added{seen} by the prevalence of mergers and star-forming galaxies beyond the cluster virial radius \citep{braglia_07, porter_07, dulcien_26xx}. However, while these processes occur in filaments, environmental effects within dense clusters, specifically ram pressure stripping and galaxy harassment, are significantly stronger \citep{gunn_72, chung_09, roberts_21, moore_96}. Consequently, galaxies in filaments can retain larger gas reservoirs than their cluster counterparts. This higher gas fraction likely suppresses bar growth, providing a plausible explanation for the \added{slightly} shorter bars observed in filament galaxies, as discussed in Section~\ref{sec:gas_fraction}.

Analyzing barred galaxies in Illustris, \citet{peschken_19} find that tidally induced bars are only slightly longer than the overall barred galaxy population at $z=0$, with the difference smaller than the associated uncertainties. This result is broadly consistent with the earlier observational result of \citet{barazza_09}, who reported that bars in clusters are on average longer than those in the field, though we note that the field sample of \citet{barazza_09} likely includes both filament and sheet galaxies.
However, recent observational studies of barred galaxies in the Virgo cluster report that bars in cluster environments are shorter and less pronounced than those in filaments and the field. Specifically, the median bar lengths are $2.54 \pm 0.34$, $3.29 \pm 0.38$, and $4.44 \pm 0.81~\mathrm{kpc}$ in the cluster, filament, and field environments, respectively \citep{aguerri_23b, cuomo_26}. Although this seems at odds with our results, we note that our sample includes barred galaxies across multiple clusters, rather than being confined to a single system like Virgo. Furthermore, \citet{cuomo_26} restricted their sample to early-type (S0–Sa, Sb) barred galaxies with $-20.8 \le M_{\rm r} \le -18.9$ mag, so differences in morphological type may contribute to the discrepancy. To test this, we restrict our sample to quiescent galaxies and plot the results in Figure~\ref{fig:mass_rbar_env_qc} in the Appendix. Except for the lowest mass bin, bars in clusters remain comparable to or larger than those in filaments.

The Virgo cluster is a dynamically young, unrelaxed system that is still forming \citep{bohringer_94, Schindler_99, Sorce_16, mihos_17, Lisker_18}, in contrast to richer, more virialized clusters such as the Coma cluster \citep{boselli_06}. Consequently, galaxies in Virgo are more likely to retain substantial gas reservoirs \citep{boselli_06}. For example, many Virgo galaxies still possess significant \ion{H}{1} gas while experiencing active ram pressure stripping \cite[e.g.,][]{gunn_72, kenney_04, chung_09} and are not yet fully quenched \citep{Koopmann_04, boselli_06}. This indicates that galaxies in Virgo are undergoing active transformation \citep{Koopmann_04} as the cluster continues to assemble via recent infall \citep{boselli_06}.
These results suggest that galaxy properties, including bar length and strength, may depend on both the evolutionary stage of the host cluster and the specific environmental conditions within the cluster.

In particular, the morphology–density relation is observed primarily in dynamically evolved regions of clusters and typically in the inner regions or certain substructures of unrelaxed clusters like Virgo \citep{fasano_15}. Therefore, it is not unexpected that Virgo galaxies may host shorter bars compared to galaxies in filaments or voids. The apparent discrepancy between our results and those reported for Virgo \citep{aguerri_23b, cuomo_26} regarding the relationship between bar length and environment may reflect these intrinsic differences in cluster properties.

In this study, we classify environments into sheet, filament, and cluster. However, even within clusters, galaxy morphology, and consequently bar fractions, vary with clustercentric radius (e.g., \citealt{lin_14, tawfeek_22}), and differences in sample selection and environmental coverage may therefore lead to divergent conclusions.
In this context, \citet{sanchez-garcia_26} show that bars amplify the impact of ram pressure stripping, producing the strongest central rejuvenation when both bars and stripping act together, underscoring the role of bars in modulating environmental effects.
Future studies based on larger samples spanning multiple clusters, while accounting for cluster substructure, local density, and clustercentric radius, will be essential to fully characterize the environmental dependence of bar length, strength, and pattern speed.

\section{What Governs Bar Length?}
\label{sec:drivers}

Having examined the effects of stellar mass, 
gas content, and environment on bar properties in the preceding sections, we now assess their relative contributions. A detailed multivariate analysis is presented in Appendix~A, and here we summarize the key results.

After controlling for stellar mass, $A_2$ emerges as the \added{strongest correlate} of bar length, regardless of whether absolute ($R_{\rm bar}$) or relative bar length ($R_{\rm bar}/R_{25}$) is considered (Figures~\ref{fig:partial} and \ref{fig:regression_beta}). This is consistent with the secular evolution picture in which bars grow stronger and longer simultaneously. 
The SFR also shows a moderate but statistically significant correlation, particularly with the relative bar length, suggesting that star-forming galaxies tend to host shorter bars relative to their disk size. The pattern speed ($\Omega_{\rm bar}$ and $\Omega_{\rm bar}/\Omega_{\rm disk}$) and gas fraction show significant partial correlations with bar length (Figure~\ref{fig:partial}), but their independent contributions become statistically insignificant in the multiple regression (Figure~\ref{fig:regression_beta}) once other parameters are taken into account.

Interestingly, the local environment $\log(\rho/\rho_0)$ shows no significant partial correlation with bar length after controlling for stellar mass ($P > 0.4$; Figure~\ref{fig:partial}), yet \added{shows a weak positive association} in the multiple regression (Figure~\ref{fig:regression_beta}). We caution that this discrepancy may arise because some of the variables are correlated with each other, which can obscure or enhance apparent relationships, rather than indicating a direct environmental influence (see Appendix A). 

\section{Conclusion and Summary} \label{sec:summary}

To disentangle the roles of stellar mass, gas content, and environment in shaping bar properties, we analyzed a sample of 170 barred galaxies from MaNGA and DESI. Using a mass-controlled approach, we investigated how bar length, strength, and pattern speed depend on both internal and external galaxy properties. Our main findings are summarized as follows.

\begin{enumerate}

\item We propose that Max$(\Delta\mu)$ can serve as an alternative proxy for bar strength, as it shows a tight correlation with $A_{2}$, supporting its reliability as a proxy. Approximately $25\%$ of barred galaxies identified by Galaxy Zoo have $A_{2} < 0.2$, suggesting that bar fractions based solely on $A_{2} \geq 0.2$ may be significantly underestimated. Caution is therefore required when comparing such results with those based on visual classifications.

\item Within each stellar mass bin, longer bars tend to be stronger and rotate more slowly, exhibiting lower $\Omega_{\rm bar}$ and $\Omega_{\rm bar}/\Omega_{\rm disk}$. 
Given this trend, the Milky Way bar length lying above the mean at its stellar mass suggests that the Milky Way may host a relatively strong bar.

\item In contrast, $\mathcal{R}$ yields the opposite trend, identifying longer bars as fast bars. This discrepancy suggests that $\mathcal{R}$ and $\Gamma$ do not trace bar rotation equivalently, and that the reported predominance of fast bars in observational studies may partly depend on how $\mathcal{R}$ is measured, rather than on the intrinsic pattern speed alone.

\item At fixed stellar mass, gas-rich galaxies tend to host shorter and weaker bars, though with considerable scatter. This is broadly consistent with numerical simulations predicting that higher gas fractions delay the secular evolution of bars toward longer, stronger, and slower-rotating configurations. 

\item 
Our results are consistent with an evolutionary scenario predicted by numerical simulations in which bars grow longer, stronger, and rotate more slowly over time.
However, a subset of bars deviates from this trend. Short, slow-rotating bars are preferentially found in low-mass systems, while bars in gas-rich galaxies can remain fast-rotating over extended periods.

\item At a given stellar mass, bars in clusters are comparable to or slightly longer than those in filaments. \added{The difference is statistically significant for relative bar length, but not for absolute bar length.}
At fixed galaxy mass, cluster bars also tend to rotate more slowly than filament bars, albeit with large scatter. 
Fast bars \added{identified by high $\Omega_{\rm bar}$ and $\Gamma$} are preferentially found in low- to intermediate-density environments, whereas slow bars are found across all environments. \added{By contrast, $\mathcal{R}$ shows no significant dependence on local density.}

\item Multivariate analysis reveals that $A_2$ is most strongly associated with both absolute ($R_{\rm bar}$) and relative bar length ($R_{\rm bar}/R_{25}$) at fixed stellar mass. The SFR and $f_{\rm gas}$ also show moderate correlations, particularly with the relative bar length. In contrast, the local environment ($\rho/\rho_0$) is only weakly and inconsistently associated with bar length once stellar mass is controlled for, suggesting that its impact is largely secondary and operates indirectly through other galaxy properties, such as gas fraction.

\end{enumerate}

We find that even at fixed stellar mass, bar lengths exhibit substantial scatter. This scatter appears to be linked to variations in bar strength, pattern speed, gas content, and environment: longer bars are preferentially associated with stronger and more slowly rotating bars, as well as with gas-poor, quenched galaxies. Collectively, these trends account for a significant fraction of the observed scatter in bar length at fixed stellar mass.

Our analysis lacks direct constraints on the bar age. Although determining the exact formation epoch of bars remains observationally challenging, recent studies using high-resolution IFU data have estimated bar formation times under the assumption that nuclear disks form rapidly after bar onset (e.g., \citealt{desafreitas_23a}). Incorporating such IFU-based bar age estimates would provide a crucial temporal dimension, enabling a more complete understanding of bar evolution.


\begin{acknowledgments}

We are grateful to the anonymous referee for their thorough review and constructive comments, which helped improve this paper.
We thank Tobias Geron for kindly sharing the data ($V_{\rm asym}$ and $r_{\rm tran}$) derived from \citet{geron_23}, which were essential for this work.
T.K. acknowledges support from the Basic Science Research Program through the National Research Foundation of Korea (NRF) funded by the Ministry of Education (No. RS-2025-25399934). 
D.A.G. is supported by STFC grants ST/T000244/1 and ST/X001075/1. 
F.F. is supported by a UKRI Future Leaders Fellowship (grant no. MR/X033740/1).
Y.H.L. is supported from the National Research Foundation of Korea (NRF) funded by the Korean government (MSIT; No. RS-2026-25482692) and by the Ministry of Education (No. RS-2023-00249435).
The work of W-T.K. was supported by the grant of the National Research Foundation of Korea (RS-2025-00517264).
M-G.P. acknowledges the support from the Basic Science Research Program through the National Research Foundation of Korea (NRF) funded by the Ministry of Education (No. 2019R1I1A3A02062242).
K.M.D. thanks the support of the Serrapilheira Institute (grant Serra-1709-17357) as well as that of the Brazilian National Research Council (CNPq grant 308584/2022-8) and of the Rio de Janeiro Research Foundation (FAPERJ grant E-08/200.335/2026), Brasil.
Y.C.C. acknowledges the support of the Coordena\c{c}\~ao de Aperfei\c{c}oamento de Pessoal de N\'{\i}vel Superior - Brasil (CAPES) - Finance Code 001, the Brazilian National Research Council (CNPq grant 200135/2025-2) and the Serrapilheira Institute (grant Serra-1709-17357).
\end{acknowledgments}




%
\facilities{Sloan, Mayall, Bok, Blanco}

\software{Astropy \citep{astropy_col_13, astropy_col_18,astropy_col_22}, SciPy \citep{Virtanen_20}, Matplotlib \citep{hunter_07}, NumPy \citep{vanderwalt_11}, BarIstA \citep{lee_25}
          }

\appendix

\section{Bar length and its strongest correlating parameters}

\begin{figure*}[ht!]
\includegraphics[width=\textwidth]{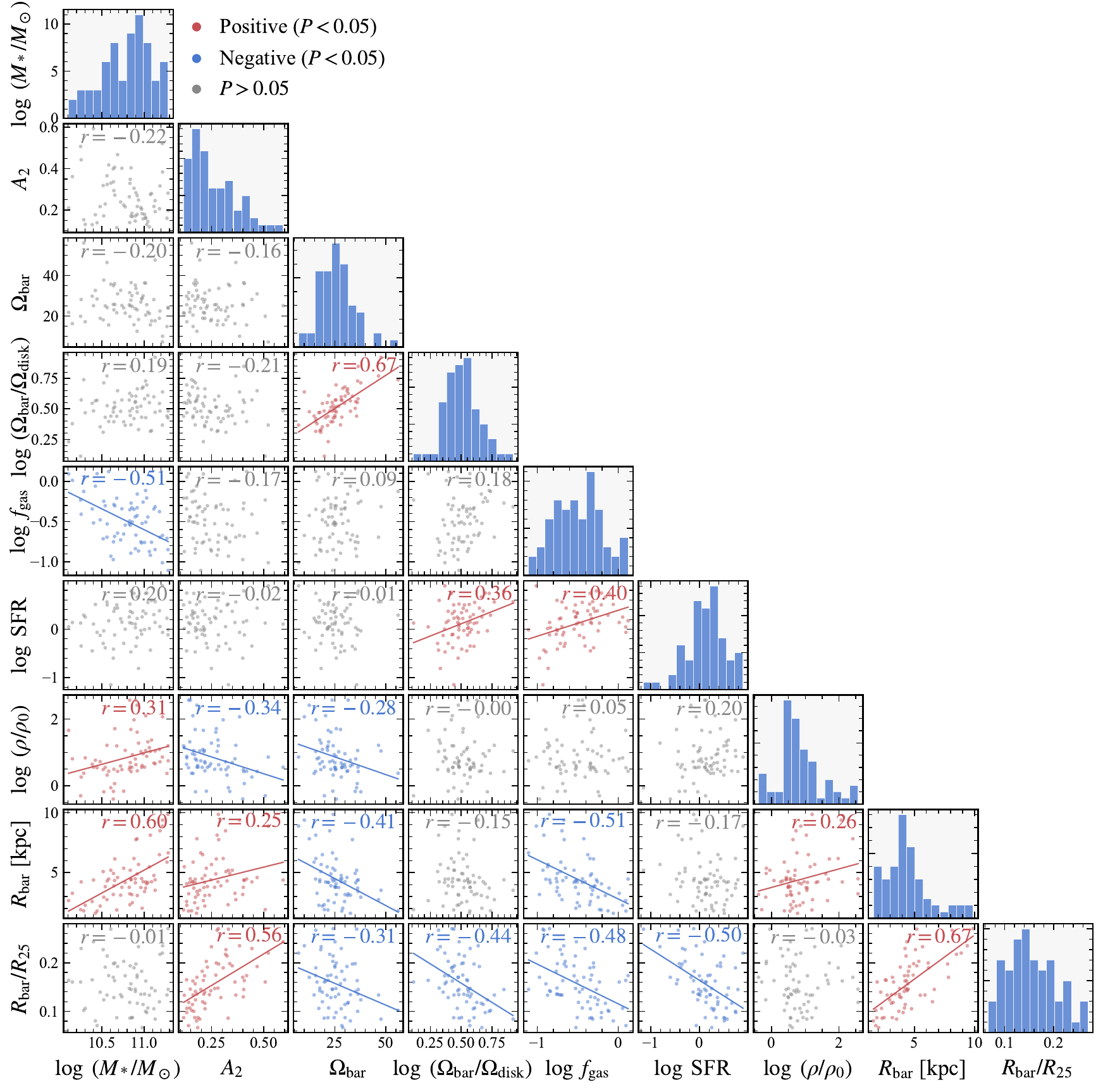}
\caption{Pairwise comparison of galaxy properties. Diagonal panels show histograms of each variable. Scatter plots for each variable pair, color-coded by the Pearson correlation: red for significant positive, blue for significant negative, and gray for non-significant correlations. Solid lines indicate linear fits for significant correlations.
$\Omega_{\mathrm{bar}}$ is in units of km s$^{-1}$ kpc$^{-1}$, and SFR is in units of $M_\odot\,\mathrm{yr}^{-1}$.
}
\label{fig:pearson}
\end{figure*}

\begin{figure*}[ht!]
\includegraphics[width=\textwidth]{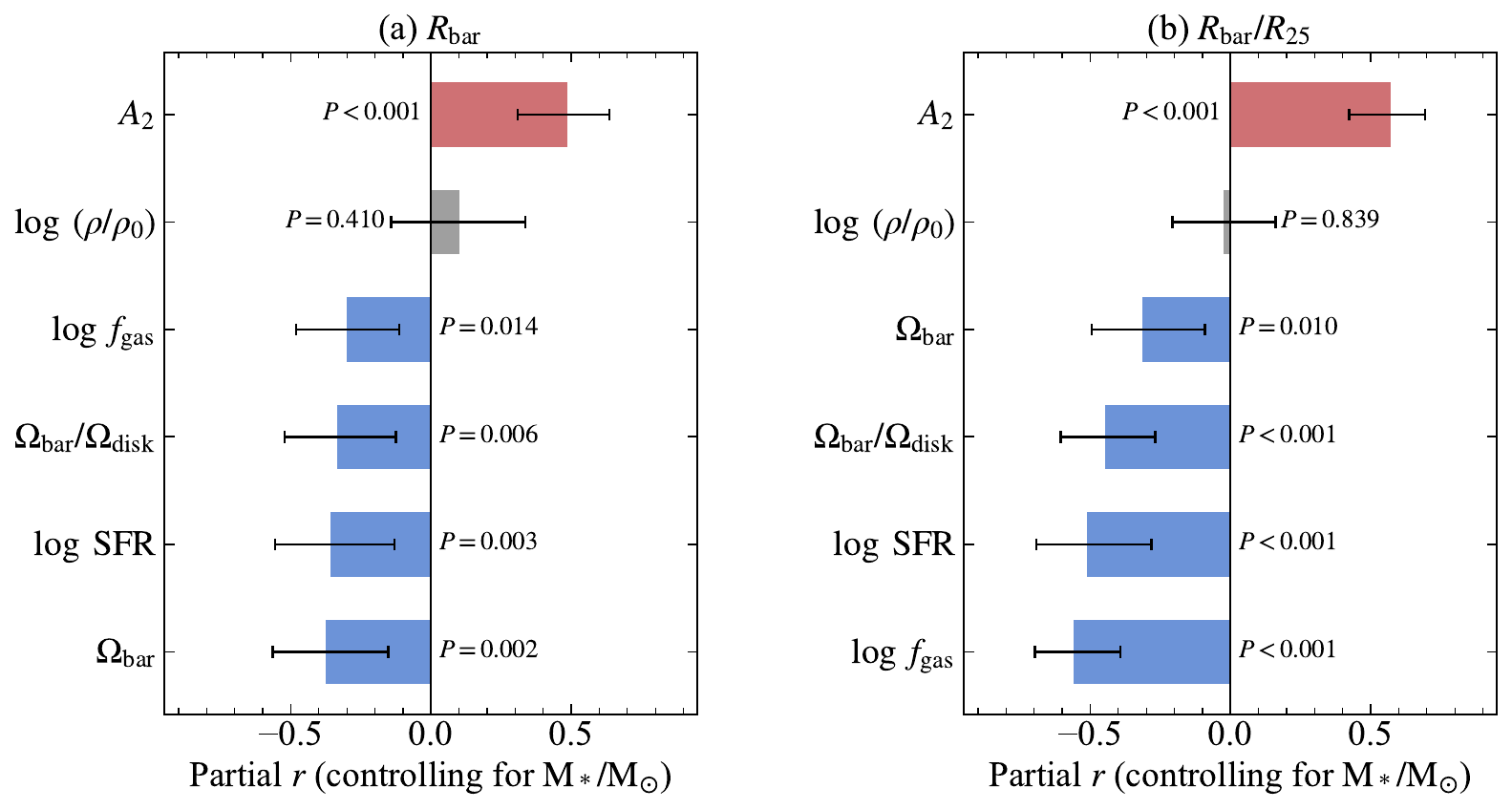}
\caption{
Pearson partial correlations of galaxy properties with bar length, controlled for galaxy stellar mass for (a) absolute bar length ($R_{\rm bar}$) and for (b) relative bar length ($R_{\rm bar}/R_{25}$). Horizontal color bars indicate the Pearson partial correlation coefficient ($r$) between each variable and the bar length, after removing the effect of galaxy stellar mass. Error bars show 95\% confidence intervals from 10,000 bootstrap resampling. Bars are color-coded by significance and sign: red for positive correlations with $P<0.05$, blue for negative correlations with $P<0.05$, and gray for non-significant correlations.}
\label{fig:partial}
\end{figure*}

\begin{figure*}[ht!]
\includegraphics[width=\textwidth]{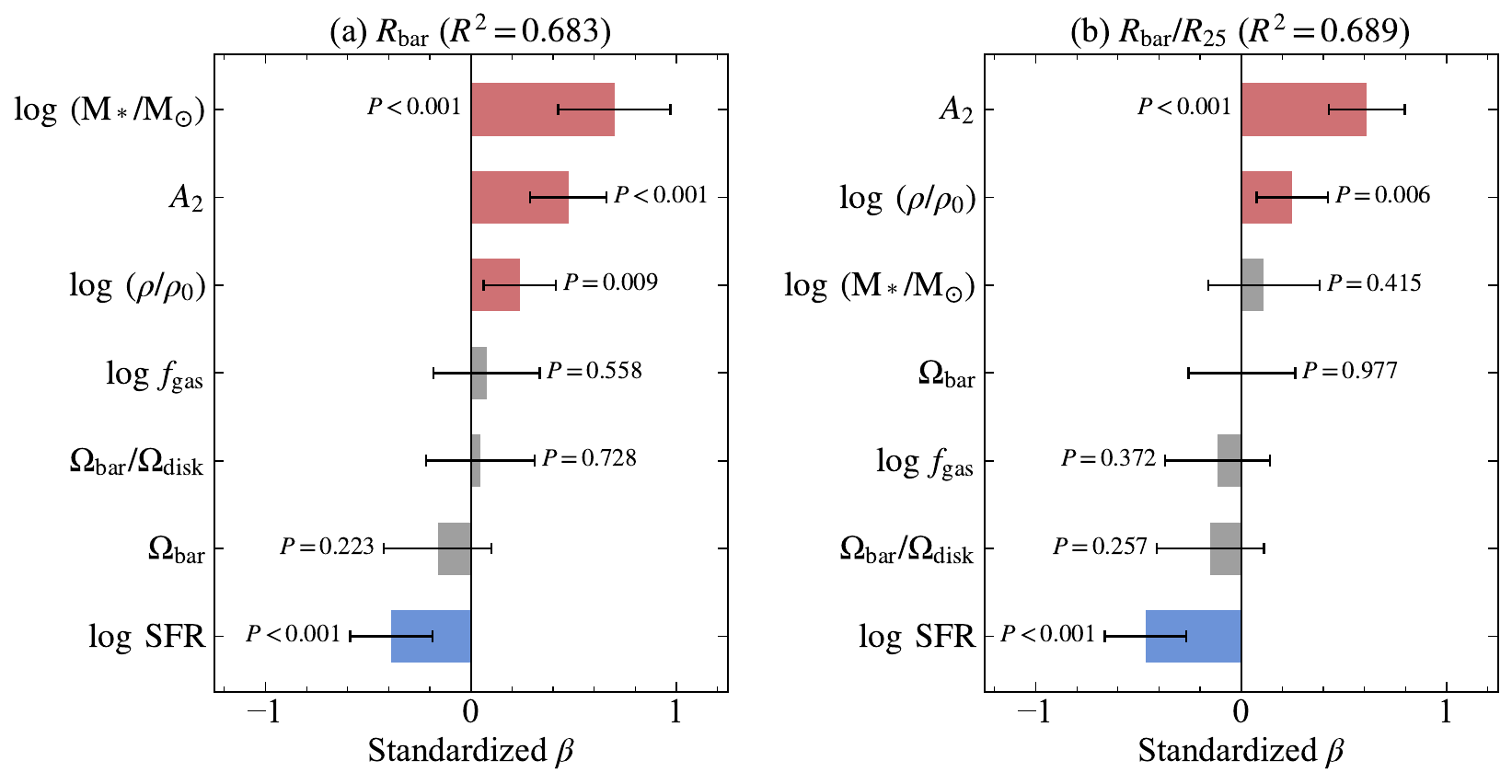}
\caption{Standardized regression coefficients ($\beta$) from multiple Ordinary Least Squares (OLS) regression predicting bar length. (a) Results for absolute bar length ($R_{\rm bar}$). (b) Results for relative bar length ($R_{\rm bar}/R_{25}$). Horizontal color bars represent standardized $\beta$ values, with 95\% confidence intervals indicated by error bars. Colors denote the direction and significance of the coefficients: red for positive correlations with $P<0.05$, blue for negative with $P<0.05$, and gray for non-significant ($P>0.05$). The coefficient of determination ($R^2$) is also indicated for each model.
}
\label{fig:regression_beta}
\end{figure*}

To investigate which galaxy parameters are most strongly related to bar length, we consider the following galaxy properties: galaxy stellar mass ($M_*/M_\odot$), bar strength ($A_2$), absolute and relative bar pattern speeds ($\Omega_{\rm bar}$ and $\Omega_{\rm bar}/\Omega_{\rm disk}$), star formation rate (SFR), total gas fraction  $(M_{\rm H\,I} + M_{\rm Mol})/M_*$ (hereafter $f_{\rm gas}$), and local density ($\rho/\rho_0$). Both the absolute bar length ($R_{\rm bar}$) and relative bar length ($R_{\rm bar}/R_{25}$) are examined separately. The final sample consists of 68 galaxies for which all these quantities are available.

We first present an overview of the distributions and pairwise correlations among all parameters in Figure~\ref{fig:pearson}. 
The figure shows Pearson correlations with points colored according to significance. This analysis highlights which parameters are likely to influence bar length and motivates further quantitative analysis. For the absolute bar length, stellar mass shows the strongest correlation ($r = 0.60$, $P < 0.001$), followed by gas fraction ($r = -0.51$) and $\Omega_{\rm bar}$ ($r = -0.41$). In contrast, the relative bar length shows virtually no correlation with stellar mass ($r = -0.007$), confirming that the relative bar length is largely independent of galaxy mass, as it is already normalized by galaxy size, $R_{25}$. Instead, $A_2$ shows the strongest correlation with relative bar length ($r = 0.56$, $P < 0.001$), followed by SFR ($r = -0.50$), gas fraction ($r = -0.48$) and $\Omega_{\rm bar}/\Omega_{\rm disk}$ ($r = -0.44$).

Next, we compute partial correlation coefficients to isolate the effect of each parameter after controlling for galaxy stellar mass. We remove the mass dependence using a linear regression approach. Specifically, for each parameter and bar length, we fit an ordinary least-squares (OLS) model as a function of stellar mass and compute the residuals. The partial correlation coefficient is then obtained as the Pearson correlation between these residuals, effectively measuring the correlation after subtracting the linear trend with mass. Uncertainties are estimated via bootstrapping ($n = 10{,}000$ realizations), with 95\% confidence intervals shown. Figure~\ref{fig:partial} displays these partial correlations along with bootstrapped 95\% confidence intervals. For the absolute bar length, $A_2$ shows the strongest partial correlation, followed by $\Omega_{\rm bar}$, SFR, $\Omega_{\rm bar}/\Omega_{\rm disk}$, and $f_{\rm gas}$. Local density exhibits no significant partial correlation. Similar trends are seen for the relative bar length, with $A_2$ and $f_{\rm gas}$ as the most influential two variables.

Finally, we perform an OLS multiple regression using standardized variables to compare the relative importance of all parameters simultaneously. The standardized $\beta$ coefficients indicate which parameters most strongly influence the dependent variable, independent of their original units. Figure~\ref{fig:regression_beta} shows the standardized $\beta$ coefficients with 95\% confidence intervals. For the absolute bar length, stellar mass, $A_2$, and SFR are the dominant factors, whereas for the relative bar length, $A_2$ and SFR remain the strongest factors and stellar mass is not significant,
consistent with its normalization by galaxy size. Other parameters, including gas fraction and relative bar pattern speed, contribute moderately to the models, while the impact of local density is not strong.

The partial correlation analysis and the standardized multiple regression probe complementary aspects of the relationships between bar length and galaxy properties. The partial correlation analysis isolates the association between each variable and bar length after controlling for stellar mass alone, whereas the regression model estimates the conditional dependence of bar length on all variables simultaneously, accounting for their covariance structure. The broad consistency  between the two methods strengthens our conclusion that $A_2$ and SFR are robust predictors of bar length. However, several notable differences merit further discussion.

The local density $\log(\rho/\rho_0)$ shows no significant partial correlation with bar length once stellar mass is controlled for ($P > 0.4$), yet emerges as a significant factor in the multiple regression ($P = 0.009$ for $R_{\rm bar}$, $P = 0.006$ for $R_{\rm bar}/R_{25}$). This discrepancy likely reflects the fact that the regression model accounts for covariance among predictors, so that the association with environment becomes apparent only after adjusting for other galaxy properties. We caution that this behavior may also arise because some of the variables are correlated with each other, which can mask or amplify apparent relationships, and therefore does not by itself imply a direct or causal influence of environment on bar length.
This interpretation is further supported by the Spearman correlation, which shows no significant association between $\log(\rho/\rho_0)$ and $R_{\rm bar}$ ($\rho=0.19, P=0.125$), in contrast to the marginally significant Pearson correlation ($r=0.26$, $P=0.031$), suggesting that the latter may be sensitive to a small number of influential points.


Both the gas fraction $f_{\rm gas}$ and SFR show significant negative partial correlations (Figure~\ref{fig:partial}) with bar length at fixed stellar mass, yet $f_{\rm gas}$ becomes non-significant in the multiple regression (Figure~\ref{fig:regression_beta}) when SFR is included. Given the moderate correlation between these two quantities ($r = 0.40$, Figure~\ref{fig:pearson}), this likely reflects their shared physical origin: gas-rich galaxies tend to be actively star-forming, making it difficult to disentangle their individual contributions in a simultaneous regression. 

Similarly, $\Omega_{\rm bar}$ and $\Omega_{\rm bar}/\Omega_{\rm disk}$ show significant negative partial correlations with bar length, consistent with the well-established trend that longer bars rotate more slowly. However, these quantities are not significant in the multiple regression, likely because their effects are partially captured by the other variables included in the model.

Taken together, our analysis indicates that $A_2$ shows the most consistent and robust association with bar length, for both absolute and relative measures. This is consistent with the picture of secular evolution in which bars grow stronger and longer simultaneously over time. SFR also emerges as a significant predictor, particularly for the relative bar length, suggesting that star-forming galaxies tend to host relatively shorter bars. While this trend is consistent with the idea that gas can inhibit bar growth \citep[e.g.,][]{athanassoula_13}, our analysis is based on statistical associations and does not by itself establish a causal mechanism. In contrast, the contribution of local environment ($\rho/\rho_0$) appears to be comparatively weak once stellar mass is controlled for, and is sensitive to the treatment of covariance among galaxy properties.


\begin{figure*}[ht!]
\includegraphics[width=\textwidth]{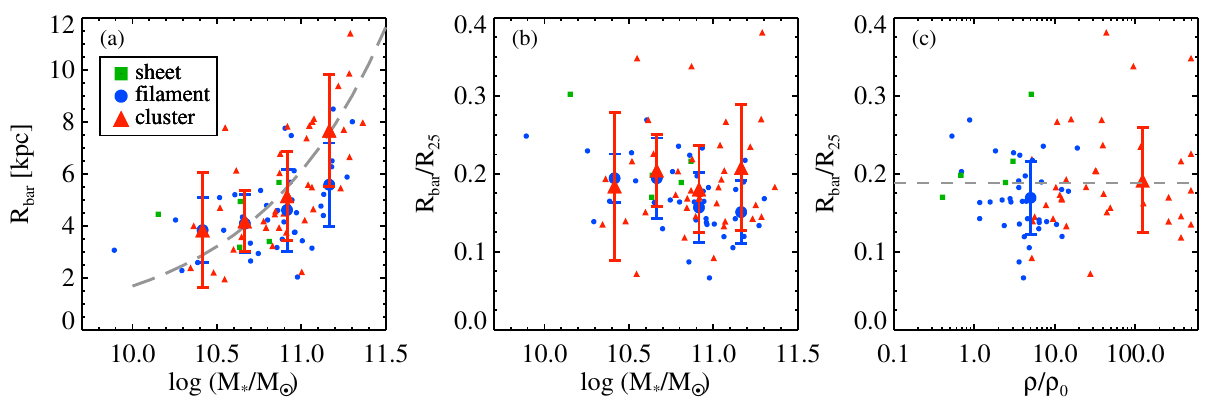}
\caption{The same as Figure~\ref{fig:mass_rbar_env}, but only for quiescent galaxies.
(a): Galaxy stellar mass and the absolute bar length. Galaxies are classified into sheets, filaments, clusters according to \citet{hahn_07} using the environmental information from GEMA-VAC (\citealt{wang_16}).
The gray dashed line represents the bar length as a function of galaxy mass measured for nearby galaxies from \citet{erwin_19}.
(b): Galaxy stellar mass and the relative bar length.
(c): Average local density within 1Mpc and the relative bar length. The gray dashed line indicates the median value for all galaxies.
}
\label{fig:mass_rbar_env_qc}
\end{figure*}


\bibliography{tkim_bar25}{}
\bibliographystyle{aasjournalv7}



\end{document}